\documentclass{article}
\usepackage{arxiv}

\usepackage{natbib}
\usepackage{booktabs}
\usepackage{balance}
\usepackage{hyperref}       
\usepackage{url}            
\usepackage{algorithm}
\usepackage{algpseudocode}
\usepackage{newfloat}
\usepackage{listings}
\usepackage{multirow} 
\usepackage{rotating}
\usepackage{tikz}
\usepackage{colortbl}
\usepackage{xcolor}
\usetikzlibrary{shapes.geometric, arrows.meta, positioning, fit, calc, backgrounds}
\usepackage{amsmath, amssymb, amsthm,bm,mathtools}

\newcommand{\vc}{\textsf{VAMEQ}}
\newtheorem{definition}{Definition}
\newtheorem{theorem}{Theorem}
\newtheorem{lemma}{Lemma}
\newtheorem{assumption}{Assumption}

\definecolor{lightgray}{gray}{0.9} 

\title{Value Anchored Reinforcement Learning in Many-Agent Systems}

\author{ \href{https://orcid.org/0000-0001-7999-0307}{\includegraphics[scale=0.06]{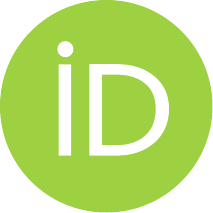}\hspace{1mm}Bikramjit Banerjee} \\
	School of Computing Sciences \& Engineering\\
	The University of Southern Mississippi\\
	Hattiesburg, MS 39406 \\
	\texttt{Bikramjit.Banerjee@usm.edu} \\
	\And
	Madan K. C. \\
	School of Computing Sciences \& Engineering\\
	The University of Southern Mississippi\\
	Hattiesburg, MS 39406 \\
	\texttt{Madan.KC@usm.edu} \\
}
\begin{document}
\date{}
\maketitle

\begin{abstract}
Mean-field RL and its variants have served as a foundation for scalable learning in many-agent systems. We note this approach has built-in assumptions of homogeneity (in the agents’ knowledge of the joint action space) and that agents are able to observe the mean-field distribution. We propose a radically different approach—Value Anchored Master Equation-based modeling of joint actions (VAME)—that relaxes these assumptions. Instead of observing/estimating other agents’ actions or the mean-fields directly, VAME agents estimate and track a latent representation of joint actions via particle filtering. To correct this estimation, VAME leverages the correlation between actions and rewards; agents observe the aggregate moments (mean and variance) of the MAS’ rewards instead of joint actions, which does not require an assumption of homogeneity. We define a VAME-relevant solution concept—the moment matched Nash equilibrium (MMNE)—and prove its existence. We further prove that when restricted to mean-field games or decentralized mean-field games, MMNE coincides with the existing corresponding target concepts, viz., the classical mean-field Nash equilibrium (MFNE) and decentralized mean-field equilibrium (DMFE) respectively, under appropriate calibration assumptions. Experimental studies show VAME converging to similar-valued policies in self-play as the best-performing MFRL baseline methods. When the best learned policies are tested against other MFRL agents, we find statistically significant win-rate advantage for VAME in some cases but not others.
\end{abstract}


\section{Introduction}
Multi-agent reinforcement learning (MARL) has achieved remarkable success in coordinating 
agents across domains ranging from traffic management and robotic swarms to decentralized economic systems~\cite{Ning24:Survey}. A primary bottleneck in these settings is the combinatorial explosion of the joint action space, which renders traditional game-theoretic computation and standard RL updates intractable as the number of agents grows. Mean-Field Reinforcement Learning (MFRL) has emerged as a powerful paradigm to circumvent this scalability barrier. By approximating the interactions of a large population through their empirical average behavior, MFRL reduces the many-agent problem to a tractable (approximate) fixed-point iteration, enabling efficient learning 
~\citep{Lasry07:Mean,Yang18:Mean}.

Despite its widespread popularity, standard MFRL rests on two restrictive assumptions.
First, it presumes \emph{homogeneity} of several kinds, one being in the agents' knowledge of the joint action space: agents must either share identical action sets or possess prior knowledge of others' action spaces to accommodate the population mean. Second, it assumes \emph{direct observability} of the mean-field distribution: agents must either observe the mean action explicitly or estimate it through synchronized communication or (im)perfect state visibility. In practical multi-agent systems---such as federated learning networks, mixed-initiative human-AI teams, or competitive markets---agents frequently operate with diverse capabilities, private action sets, and limited visibility into others' decisions. Further, in competitive settings, agents have an incentive to deceive or hide their actions. Enforcing mean-field observability in such settings may thus be impractical.

To overcome these limitations, we propose a fundamentally different paradigm: \emph{Value Anchored Master Equation-based modeling of joint actions (VAME)}. Rather than attempting to observe or estimate the mean-field distribution directly, VAME operates on a latent representation of the joint actions. Each agent maintains a particle filter that tracks the evolution of this latent population distribution according to a learned master equation. Crucially, instead of relying on mean-field observations, VAME anchors its estimation to the intrinsic correlation between actions and outcomes: agents only observe the aggregate empirical moments (mean and variance) of the population's {\em rewards}.
This eliminates the need for homogeneity in action spaces or direct observability of the mean-field distribution, while preserving the scalability benefits of mean-field theory.

Our work makes the following key contributions:
\begin{itemize}
    \item 
    We define a new solution concept, the \emph{Moment-Matched Nash Equilibrium (MMNE)}, and rigorously prove its existence under appropriate conditions. We further prove that MMNE reduces to the classical mean-field Nash equilibrium (MFNE) and to decentralized mean-field equilibrium (DMFE) under exact calibration conditions.
    \item 
    We introduce VAME, a novel MARL architecture that relaxes both homogeneity and mean-field observability assumptions. By projecting (potentially heterogeneous) action spaces into a latent signature space, tracking its dynamics via a particle filter, and correcting the estimate against observed reward moments, VAME agents condition their critics on population structure without ever observing private actions or mean fields.
    \item 
    We evaluate VAME across three benchmark many-agent environments. Results demonstrate that VAME learns policies with comparable values to established MFRL baselines in self-play, while the best (in terms of self-play performance) VAME policy is found to be competitive against baselines in asymmetric settings, even when reward moments are observed infrequently in the execution phase.
\end{itemize}

\section{Background}
\paragraph{Stochastic Games.}
An $N$-player stochastic game is a tuple $\langle \mathcal{S}, \mathcal{A}, T,\allowbreak \{R^i\}_{i=1}^N, \mu_0,\gamma\rangle$ where $\mathcal{S}=\prod_{i=1}^{N} \mathcal{S}^i$ and $\mathcal{A}=\prod_{i=1}^{N} \mathcal{A}^i$ are {\em joint} states and actions of the agents, with $\mathcal{S}^i$ and $\mathcal{A}^i$ being the $i$-th agent's local state and action. The shared environment transitions via $T:\mathcal{S}\times\mathcal{A}\mapsto\Delta(\mathcal{S})$ due to the agents' joint actions, and the $i$-th agent receives rewards $R^i(\mathcal{S},\mathcal{A})$ that depends on the joint actions. $\mu_0\in\Delta(\mathcal{S})$ is an initial distribution over joint states. Agents aim to determine policies, $\pi^i:\mathcal{S}^i\mapsto\Delta(\mathcal{A}^i)$, that map their local states to probability distributions over their actions, such that their discounted sum of rewards are maximized, with $\gamma\in [0,1)$ being the discount factor. Formally, agent $i$ wishes to maximize 
\[J^i(\pi^i,\pi^{-i})=\sum_t\gamma^t\mathbb{E}_{\mu_0,\pi^i,\pi^{-i},T}[
R^i(s_t,a_t)],\] 
where $-i$ refers jointly to all agents except $i$ and the expectation is taken over $s_0\sim\mu_0(.),a^i_t\sim\pi^i(\cdot|s^i_t),a^{-i}_t\sim\pi^{-i}(\cdot|s^{-i}_t),s_{t+1}\sim T(\cdot|s_t,a_t)$. 
However, since an agent's reward depends on joint actions, no agent's optimal objective can be defined in isolation. Instead, a joint policy profile $\langle \pi^1,\pi^2,\ldots,\pi^N\rangle$ is defined as a Nash equilibrium (NE) iff
\[J^i(\pi^i,\pi^{-i})\ge J^i(\tilde{\pi}^i,\pi^{-i}),~\forall i,\tilde{\pi}^i,\]
i.e., no agent has any incentive for unilateral deviation from its NE policy.
To facilitate the computation of the objective for RL, state and action value functions are often used:
\begin{equation}
v^i_\pi(s)=\sum_t\gamma^t \mathbb{E}_{\pi,T}[R^i(s_t,a_t\sim\pi) | s_0=s]
\label{eq:v_s}
\end{equation}

\begin{equation}
Q^i_\pi(s,a)=R^i(s,a)+\gamma\mathbb{E}_{s'\sim T(\cdot|s,a)}[v^i_\pi(s')]
\label{eq:q_sa}
\end{equation}

\paragraph{Mean-Field Games.}
The class of {\em mean field games} (MFG) extends stochastic games to the limiting case $N\rightarrow\infty$~\citep{Weintraub05:Oblivious,Lasry07:Mean}. In MFGs, the agent population's behavior is summarized via the empirical distribution over actions, $\bar{\mathbf{a}}=\frac{1}{N}\sum_j\mathbb{E}_{a^j\sim\pi^j}[\cdot]$, into the objective $J^i(\pi^i,\bar{\mathbf{a}})$. These games traditionally assume (1) anonymity, i.e., $i$'s rewards depends on $j$'s actions {\em only} through $\bar{\mathbf{a}}$ and the agents are thus exchangeable, and (2) homogeneity, i.e., all agents share the same $R$ function. Although work on finite populations do not require this notion of homogeneity, a different notion of homogeneity is still prevalent: to utilize $\bar{\mathbf{a}}$, agents must either share a common action space or at least be aware of other agents' action spaces. We seek to relax this as well. The mean-field NE (MFNE) is defined~\citep{Lauriere22:Learning} as follows:
\begin{definition}[MFNE]
\label{def:mfne}
It is a tuple $(\{\pi^{i,*}\}, \bar{\mathbf{a}}^*)$ satisfying:
\begin{enumerate}
    \item $\pi^{i,*} \in \arg\max_{\pi} J^i(\pi, \bar{\mathbf{a}}^*), \quad \forall i \in \{1,\dots,N\}$,
    \item $\bar{\mathbf{a}}^* = \frac{1}{N}\sum_{i=1}^N \mathbb{E}_{s\sim\mu^\ast,a^i \sim \pi^{i,*}(\cdot|s,\bar{\mathbf{a}}^*)}[a^i]$, where $\mu^*$ is the stationary state distribution induced by $\{\pi^{i,*}\}$ and $T$. 
\end{enumerate}
\end{definition}

\citet{Subramanian22:Decentralized} present Decentralized Mean Field Games (DMFG) with a corresponding solution concept for the case of heterogeneous action spaces, called Decentralized Mean Field Equilibrium (DMFE). They assume that each agent's estimate of the mean-field, $\mu^i(s^i)$ for agent $i$ in local state $s^i$, coincides with the true mean-field ($\mu(s^i)\in\mathcal{M}$) after a finite number of episodes. The transition and reward functions of the game are also functions of the true mean-field $\mu$. They restrict the agents' policy sets to Markov policies and define two mappings: 
\begin{itemize}
\item $\Phi:\mathcal{M}\mapsto 2^\Pi$, such that $\Phi(\mu^i)=\{\pi^i\in\Pi^i: \pi^i\text{ is optimal for }\mu^i\}$
\item $\Psi:\Pi\mapsto\mathcal{M}$ that maps the joint policy to the true mean-field, $\mu=\Psi(\{\pi^i\})$. It is also assumed that $\Psi$ maps an agent's individual policy to its own estimate of the mean-field, $\mu^i=\Psi(\pi^i)$, but these estimates coincide with the true mean field $\mu$ after sufficient episodes.
\end{itemize}
The DMFE is then defined as follows;
\begin{definition}[DMFE]
\label{def:dmfe}
The DMFE of agent $i$ is a pair $(\pi^i_{\ast},\mu^i_\ast)\in\Pi^i\times\mathcal{M}$ if $\pi^i_\ast\in\Phi(\mu^i_\ast)$ and $\mu^i_\ast=\Psi(\pi^i_\ast)$. Here $\pi^i_\ast$ is the best response to $\mu^i_\ast$ and $\mu^i_\ast$ is the mean field estimate of $i$ when it plays $\pi^i_\ast$.
\end{definition}
Although~\citet{Subramanian22:Decentralized} define the mean-field over the state space $\mu(s)$, their experiments use the mean action distribution $\mu_a=\bar{\mathbf{a}}$. As the agents can have heterogeneous action spaces, the support of $\bar{\mathbf{a}}$ spans the maximum sized action space over all types of agents within each team.

\paragraph{Mean-Field MARL} For finite populations,~\citet{Yang18:Mean} approximate the action value function (Eq.~\ref{eq:q_sa}) using additive pair-wise Q-value functions, $Q^i(s,a^i,a^k)$, for agents $k$ in the neighborhood $N^i$ of agent $i$, and Taylor series expansion:
\begin{equation}
Q^i(s,a)=\frac{1}{|N^i|}\sum_{k} Q^i(s,a^i,a^k)\approx Q^i(s,a^i,\bar{a}^i)
\end{equation}
where $\bar{a}^i=\frac{1}{|N^i|}\sum_{k\in N^i}a^k$ is the mean-action in $i$'s neighborhood. 
Their algorithm, called Mean-Field Q-learning (MFQ), performs the following updates:
\[Q^i(s_t,a_t^i,\bar{a}_t^i) = (1-\alpha)Q^i(s_t,a_t^i,\bar{a}_t^i) + \alpha \left[r_t^i + \gamma v^i(s_{t+1}) \right]\]
\[v^i(s_{t+1}) = \sum_{a_{t+1}^i} \pi^i \left( a_{t+1}^i \mid s_{t+1}, \bar{a}_t^i \right) Q^i \left(s_{t+1},a_{t+1}^i,\bar{a}_t^i\right)\]
\[\bar{a}_t^i = \frac{1}{N^i}\sum_{k\neq i}a_t^k,\qquad a_t^k\sim\pi^k\left(\cdot\mid s_t,\bar{a}_{t-1}^k\right)\]
{\small\begin{equation}
\pi^i\left(a_t^i\mid s_t,\bar{a}_{t-1}^i\right) = \frac{\exp\left(\beta Q^i \left(s_t,a_t^i,\bar{a}_{t-1}^i \right) \right)}{\sum_{a_t^{i'}\in \mathcal{A}^i}\exp\left(\beta Q^i\left(s_t,a_t^{i'},\bar{a}_{t-1}^i\right)\right)}
\label{eq:mfq_policy}
\end{equation}}

\citet{Yang18:Mean} prove that Q-values updated as above converge to Nash-Q values~\citep{Hu98:Nash}. It is also known that an MFNE constitutes an approximate Nash equilibrium in the corresponding finite population version~\citep{Lauriere22:Learning}, with the approximation approaching the MFNE as $N\rightarrow\infty$. Although not strictly guaranteed due to non-uniqueness, one may expect that MFQ policies (Eq.~\ref{eq:mfq_policy}) converge to some neighborhood of an MFNE, with the size of the neighborhood being a decreasing function of $N$.

\section{Related Work}
\citet{Subramanian21:Partially} argue that due to dynamism, MFQ's agent neighborhoods need to be large enough for it to work. Additionally, MFQ agents must observe the global state $s_t$. They propose partially observable MFQ (POMFQ) that relax these assumptions by maintaining a categorical distribution for the mean action parameter with Dirichlet prior and Bayesian update (hence Dirichlet posterior as well). They show that the resulting Q-values also converge to Nash-Q, but can handle noise resulting from dynamic neighborhoods more effectively than MFQ. \citet{He24:Modeling} address a similar decentralized training (DTDE) setting with anonymity-induced {\em action configurations} that are quite similar to mean actions. Their method---Interactive A2C with Dirichlet Multinomial modeling (IA2C++DM; henceforth IA2CDM)---uses a Dirichlet multinomial model with Bayesian update over the action configurations that are only {\em noisily observed}; they show that the predictive accuracy of this model improves with increasing $N$. We use MFQ, POMFQ and IA2CDM as baselines in our experimental evaluation.

Our approach also has similarity with recent work that model population level behavior in addition to mean actions, to address infinite population MFGs~\cite{Perrin22:Generalization,Wu24:Population}, control the density of physical robot swarms~\cite{Cui24:Density}, or integrate graph attention mechanism for weighted mean field~\cite{Hao23:GAT-MF}, although all of these methods continue to assume homogeneity. Very few have addressed heterogeneity, e.g., diverse agent types~\cite{Subramanian20:Multitype} and diverse influence on the collective~\cite{Wang24:Adaptive}, albeit still assuming homogeneous action spaces and observability of mean-field distributions. In fact,~\citet{Subramanian20:Multitype} mention addressing heterogeneous action spaces as a future direction, and follow-up with their study of DMFGs~\cite{Subramanian22:Decentralized} where agents' action spaces can be heterogeneous but they must still observe the mean-field distributions within their neighborhoods. We go one step further. Not only can the agents' action spaces be diverse, but the agents can also be oblivious to other agents' action spaces and forgo the observation of mean-field distribution altogether.

\section{Modeling the Unobserved Mean-Field} 
Our setting encompasses MFGs~\cite{Lasry07:Mean} with strong homegeneity and exchangeability assumptions, as well as DMFGs~\cite{Subramanian22:Decentralized} where action spaces $\mathcal{A}^i$ may be structurally heterogeneous across agents. Our key point of departure is \emph{limited observability}: agents do not observe other agents' private actions or rewards, or even mean-field distributions. Instead, they estimate a {\em latent} representation of the joint action, $\boldsymbol{\zeta}\in\mathbb{R}^{d_{\text{macro}}}$, and  the environment broadcasts a low-dimensional aggregate reward statistic $\mathbf{y}_t = [\mu_{r_t},\;\sigma^2_{r_t}]^\top \in \mathbb{R}^2$
at each step, comprising empirical moments (here, mean and variance) of rewards across the population. We find this signal to be sufficient to anchor macroscopic predictions.

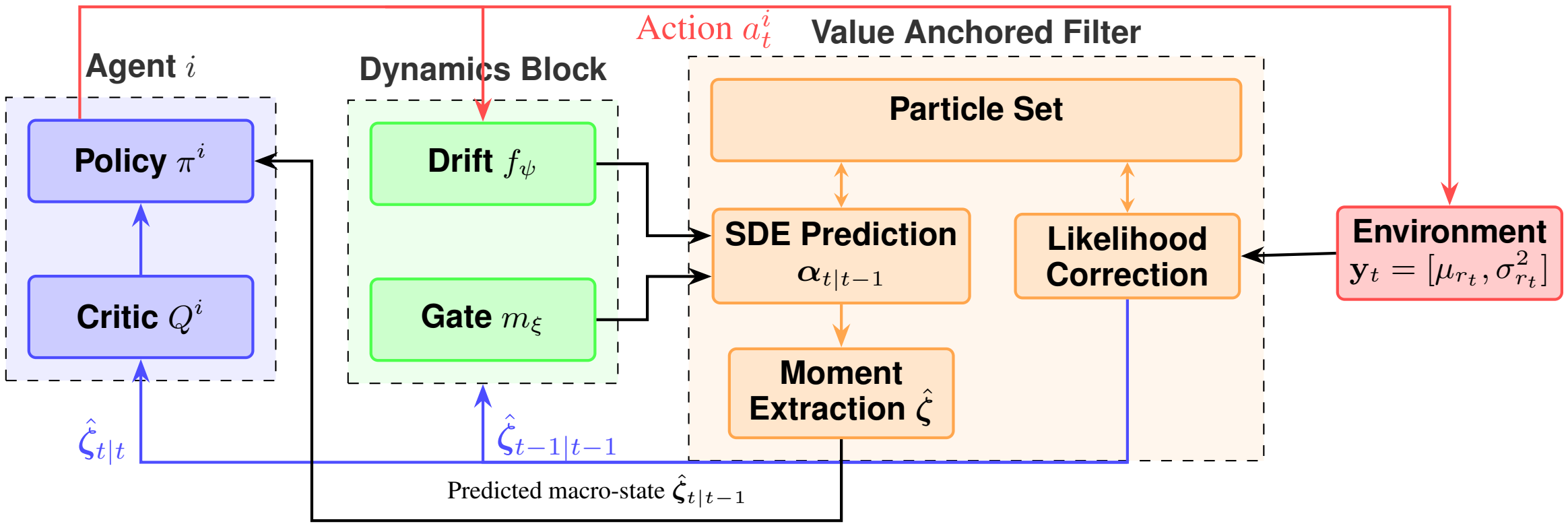
\begin{figure*}[htbp]
    \centering
    \begin{tikzpicture}[
    >=Stealth,
    module/.style={rectangle, draw, fill=white, rounded corners=2pt, minimum width=2.2cm, minimum height=0.8cm, align=center, font=\small\sffamily\bfseries, line width=0.8pt},
    process/.style={rectangle, draw, fill=white, rounded corners=2pt, minimum width=2.2cm, minimum height=0.7cm, align=center, font=\footnotesize\sffamily, line width=0.7pt},
    agent_color/.style={fill=blue!20, draw=blue!70},
    filter_color/.style={fill=orange!20, draw=orange!70},
    dyn_color/.style={fill=green!20, draw=green!70},
    env_color/.style={fill=red!20, draw=red!70},
    box_label/.style={font=\small\sffamily\bfseries, text=black!80}
]
    \node[module, agent_color] (policy) {Policy $\pi^i$};
    \node[module, agent_color, below=20pt of policy] (critic) {Critic $Q^i$};
    
    \begin{scope}[on background layer]
        \node[draw, dashed, fill=blue!7, inner sep=6pt, fit=(policy) (critic), label={[box_label]above:Agent $i$}] (box_agent) {};
    \end{scope}

    \node[module, dyn_color, right=26pt of box_agent.east, yshift=21pt] (drift) {Drift $f_\psi$};
    \node[module, dyn_color, below=20pt of drift] (gate) {Gate $m_\xi$};

    \begin{scope}[on background layer]
        \node[draw, dashed, fill=green!7, inner sep=6pt, fit=(drift) (gate), label={[box_label]above:Dynamics Block}] (box_model) {};
    \end{scope}
    
    \node[module, filter_color, right=26pt of box_model.east, yshift=-4pt] (sde) {SDE Prediction \\ $\bm{\alpha}_{t|t-1}$}; 
    \node[module, filter_color, below=12pt of sde] (moments) {Moment \\ Extraction $\hat{\boldsymbol{\zeta}}$}; 
    \node[module, filter_color, right=12pt of sde] (correction) {Likelihood \\ Correction};

    \node[module, filter_color, 
      above=38pt of $(sde.north west)!0.5!(correction.north east)$, 
      anchor=south,                                             
      fit={(sde.west) (correction.east)},                           
      inner xsep=0pt] (particles) {Particle Set};                  
 
    \begin{scope}[on background layer]
        \node[draw, dashed, fill=orange!7, inner sep=6pt, fit=(sde) (moments) (correction) (particles), label={[box_label]above:Value Anchored Filter}] (box_filter) {};
    \end{scope}
    
    \node[module, env_color, right=20pt of box_filter.east, yshift=1.5pt, align=center] (env) {Environment \\ $\mathbf{y}_t=[\mu_{r_t},\sigma^2_{r_t}]$};
        
    \draw[<->, >=stealth, thick, orange!70] (sde.north) -- (sde.north |- particles.south);
    \draw[<->, >=stealth, thick, orange!70] (correction.north) -- (correction.north |- particles.south);
    \draw[->, thick, orange!70] (sde.south) -- (moments.north);
    
    \draw[->, thick, blue!70] (critic.north) -- (policy.south);

    \draw[->, thick, red!70] ($ (policy.north) + (-0.6,0) $) |- ++(3,1.1) coordinate (fork) -| ($ (env.north) + (0.0,0) $) 
         node[pos=0.15, below=-3pt] {Action $a^i_t$};
    \draw[->, thick, red!70] (fork) -| (drift.north);

    \draw[->, thick] ($ (drift.east) + (0,0) $) -- ++(0.5,0) |- ($ (sde.west) + (0,0.2) $)
        ; 
    
    \draw[->, thick] (gate.east) -- ++(0.5,0) |- ($ (sde.west) + (0,-0.2) $) 
        ; 

    \draw[->, thick] (env.west) -- (correction.east) 
         node[pos=0.25, below, font=\scriptsize] {}; 
    
    \draw[->, thick, blue!70] (correction.south) -- ++(0,-1.6) coordinate (fork1) -| (critic.south)
        node[pos=0.6, left] {$\hat{\boldsymbol{\zeta}}_{t|t}$};
    \draw[->, thick, blue!70] (fork1) -| (box_model.south)
        node[pos=0.66, right, anchor=west] {$\hat{\boldsymbol{\zeta}}_{t-1|t-1}$};
    
    \draw[->, thick] (moments.south) |- ++(-5.2, -0.8)
         node[pos=0.73, above, font=\scriptsize] {Predicted macro-state $\hat{\boldsymbol{\zeta}}_{t|t-1}$} |- (policy.east);

    \end{tikzpicture}
    \caption{Architecture of \vc. Some edges are colored to minimize label ambiguity.}
    \label{fig:architecture}
\end{figure*}
The agent's value function is conditioned on its estimate of the macroscopic summary,
$Q^i(s^i, a^i, \hat{\boldsymbol{\zeta}}; \mathbf{w}^i) \in \mathbb{R}$,
with $\mathbf{w}^i$ being the parameters of the $Q^i$ function approximator. 
By receiving $\hat{\boldsymbol{\zeta}}$ as input, the critic implicitly accounts for population-level strategy distributions, 
with a moment-based representation that captures variance and higher-order structure.
Similar to~\cite{Yang18:Mean,Subramanian21:Partially,Subramanian22:Decentralized}, the agent's policy is $\pi^i(a^i|s^i,\hat{\boldsymbol{\zeta}}; \mathbf{w}^i)=\frac{\exp(Q^i(s^i,a^i,\hat{\boldsymbol{\zeta}};\mathbf{w}^i)/\tau)}{\int_{\mathcal{A}^i}\exp(Q^i(s^i,a',\hat{\boldsymbol{\zeta}};\mathbf{w}^i)/\tau) da'}$. We present more details of the representation $\boldsymbol{\zeta}$ next.

\subsection{Macroscopic Representation}

We define \emph{action signature} for agent $i$ at time $t$ as a vector $\bm{\alpha}^i_t = \mathcal{E}^i(a^i_t) \in \mathbb{R}^{d_V}$, where $\mathcal{E}^i: \mathcal{A}^i \to 
\mathbb{R}^{d_V}$ is a fixed projection map of actions~\footnote{Actions may be one-hot vectorized before mapping, if discrete. Continuous valued actions may be embedded directly.}.
The population is represented as an ensemble of particles in $\mathbb{R}^{d_V}$, with macroscopic state encoded by the probability density $P_t(\bm{\alpha})$ over $\mathbb{R}^{d_V}$, where $P_t(\bm{\alpha})d\bm{\alpha}$ denotes the proportion of agents with action signatures in $[\bm{\alpha}, \bm{\alpha}+d\bm{\alpha}]$.

To condition the individual critics on population structure without tracking $N$ agents, we extract a fixed-dimensional summary vector $\boldsymbol{\zeta}_t \in \mathbb{R}^{d_{\text{macro}}}$ comprising the first two moments of $P_t$:
\begin{equation}
\boldsymbol{\zeta}_t = \begin{bmatrix} \bar{\bm{\alpha}}_t \\ \text{vec}(\mathbf{C}_t) \end{bmatrix}
\label{eq:macro_summary}
\end{equation}
where $\bar{\bm{\alpha}}_t = \int_{\mathbb{R}^{d_V}}
\bm{\alpha} P_t(\bm{\alpha}) \, d\bm{\alpha}$ is the population mean signature, $\mathbf{C}_t = \int_{\mathbb{R}^{d_V}} 
(\bm{\alpha} - \bar{\bm{\alpha}}_t)(\bm{\alpha} - \bar{\bm{\alpha}}_t)^\top P_t(\bm{\alpha})\, d\bm{\alpha}$ is the covariance matrix, $d_{\text{macro}} = d_V + d_V^2$, and $\text{vec}(X)$ stacks the columns of matrix $X$. 
We use an agent's estimate of the {\em population's} $\boldsymbol{\zeta}_t$ as a substitute for joint/mean action used in their critics. As the joint actions move in the joint signature space, an agent must be able to track its evolution, which we describe next.

\subsection{ME Dynamics over Action Signature Space}
The evolution of $P_t(\bm{\alpha})$ is governed by a master equation (ME) derived from agent dynamics. 
The instantaneous drift of a single agent's signature is determined by its policy. Aggregating over the population yields a velocity field $\mathbf{u}(\bm{\alpha}, \boldsymbol{\zeta}_t) \in \mathbb{R}^{d_V}$ that describes the expected change in $\bm{\alpha}$ conditioned on the macroscopic state. To prevent extrapolation-induced blowup during cross-policy evaluation, we gate the drift output by a confidence scalar $\beta_t \in (0,1)$. The density satisfies the Fokker-Planck equation~\citep{Gardiner04:Handbook}:
{\small \begin{equation}
\frac{\partial P_t(\bm{\alpha})}{\partial t} = -\nabla_{\bm{\alpha}}^\top \left[ \mathbf{u}(\bm{\alpha}, \boldsymbol{\zeta}_t) P_t(\bm{\alpha}) \right] + \nabla_{\bm{\alpha}}^\top \left[ \mathbf{D} \nabla_{\bm{\alpha}} P_t(\bm{\alpha}) \right],
\label{eq:fokker_planck}
\end{equation}}
where $\nabla_{\bm{\alpha}} \in \mathbb{R}^{d_V}$ is the gradient operator, $\mathbf{D} \in \mathbb{R}^{d_V \times d_V}$ is a symmetric positive semi-definite diffusion matrix, and $\mathbf{u}(\bm{\alpha}, \boldsymbol{\zeta}_t) = \beta_t f_\psi(\bm{\alpha}, \boldsymbol{\zeta}_t)$. Here, $f_\psi: \mathbb{R}^{d_V} \times \mathbb{R}^{d_{\text{macro}}} \to \mathbb{R}^{d_V}$ approximates the raw drift (e.g. via a neural network), and $\beta_t = \sigma(m_\xi(\hat{\boldsymbol{\zeta}}_t))$ with $\sigma(\cdot)$ the sigmoid function and $m_\xi: \mathbb{R}^{d_{\text{macro}}} \to \mathbb{R}$ can be a confidence gate network parameterized by $\xi$. Eq.~\ref{eq:fokker_planck} is the continuous limit of the discrete master equation, with the generator replaced by a differential operator defined by the gated drift and diffusion terms.

\section{Theoretical Results}
\label{sec:theoretical_results}
Let $\mathcal{X} \subset \mathbb{R}^{d_V}$ be a compact convex domain with non-empty interior and $C^2$ boundary containing the support of action signatures, where $d_V\geq 2$. Let $\mathcal{Z} \subset \mathbb{R}^{d_{\text{macro}}}$ be the admissible set of macro-states and $\mathcal{M}:\mathcal{P}(\mathcal{X})\to\mathcal{Z}$ be the moment-extraction functional corresponding to Eq.~\ref{eq:macro_summary}, i.e.,
$$\mathcal{M}(P) \;=\; \begin{bmatrix} \displaystyle\int_{\mathcal{X}} \bm{\alpha}\,P(\bm{\alpha})\,d\bm{\alpha} \\[6pt] \displaystyle\text{vec}\!\left(\int_{\mathcal{X}}(\bm{\alpha}-\bar{\bm{\alpha}}(P))(\bm{\alpha}-\bar{\bm{\alpha}}(P))^\top P(\bm{\alpha})\,d\bm{\alpha}\right) \end{bmatrix},$$
where $\bar{\bm{\alpha}}(P) := \int_{\mathcal{X}}\bm{\alpha}\,P(\bm{\alpha})\,d\bm{\alpha}$. We also define a {\em best response} function as $\mathcal{B}: \mathcal{Z} \to \Pi^N$, $\mathcal{B}(\boldsymbol{\zeta}) \coloneqq \left\{ \pi^i_{\text{BR}}(\cdot \mid \boldsymbol{\zeta}) \right\}_{i=1}^N$, where $\pi^i_{\text{BR}}(\cdot \mid \boldsymbol{\zeta}) \in \arg\max_{\pi} J^i(\pi, \boldsymbol{\zeta})$.

Now we define the solution concept for our setting: the {\em Moment-Matched Nash Equilibrium} (MMNE).
\begin{definition}[MMNE]
\label{def:mmne}
A profile of policies $\{\pi^i\}_{i=1}^N$ and a macro-state $\boldsymbol{\zeta}^* \in \mathcal{Z}$ constitute a Moment-Matched Nash Equilibrium if:
\begin{enumerate}
    \item \textbf{Best Response:} For each $i$, $\pi^i \in \mathcal{B}(\boldsymbol{\zeta}^*)$
    given the population moment summary $\boldsymbol{\zeta}^*$.
    \item \textbf{Moment Consistency:} The stationary population density $P^*_{\boldsymbol{\zeta}^*}$ induced by the drift $\mathbf{u}(\cdot, \boldsymbol{\zeta}^*)$ under the 
joint policy $\{\pi^i\}$ yields moments matching $\boldsymbol{\zeta}^*$, i.e., 
$\boldsymbol{\zeta}^* = \mathcal{M}(P^*_{\boldsymbol{\zeta}^*}),$
\end{enumerate}
\end{definition}
Is a stationary population density $P^*_{\boldsymbol{\zeta}}$ guaranteed to exist? Is an MMNE guaranteed to exist? Lemma~\ref{lem:rev_stationarity} and Theorem~\ref{thm:mmne_existence} answer these questions in the affirmative (proofs in Appendix~\ref{sec:proof_lemma_1} and~\ref{sec:proof_theorem_1} respectively) under the following set of assumptions.

\begin{assumption}
\label{ass:reg_dynamics}
We make the following assumptions:
\begin{enumerate}
    \item \textbf{Domain and boundary condition:} Let $\mathbf{n}$ be the outward unit normal. The Fokker--Planck equation is equipped with reflecting, zero-flux boundary conditions:
    \begin{align}
        \partial_t P_t = \mathcal{L}_{\boldsymbol{\zeta}}P_t
        =\nabla_{\bm{\alpha}}\cdot\bigl(\mathbf{D}\nabla_{\bm{\alpha}} P_t-\mathbf{u}(\cdot,\boldsymbol{\zeta})P_t\bigr)
        &&\text{in }\operatorname{int}(\mathcal{X}),\nonumber\\
        \bigl(\mathbf{D}\nabla_{\bm{\alpha}} P_t-\mathbf{u}(\cdot,\boldsymbol{\zeta})P_t\bigr)\cdot\mathbf{n}
        =0 &&\text{on }\partial\mathcal{X}.
        \label{eq:rev_noflux}
    \end{align}
    This is a condition on the total probability flux, leading to conservation of mass when the drift has a nonzero normal component.
    \item \textbf{Lipschitz Drift and Gate:} 
    The effective drift $\mathbf{u}(\boldsymbol{\alpha},\boldsymbol{\zeta}) = \beta(\boldsymbol{\zeta})\,f_\psi(\boldsymbol{\alpha},\boldsymbol{\zeta})$ is defined as the aggregate velocity field induced by the best-response profile at $\boldsymbol{\zeta}$, i.e., $\mathbf{u}(\boldsymbol{\alpha},\boldsymbol{\zeta}) = \mathbf{U}_{\text{true}}(\boldsymbol{\alpha},\mathcal{B}(\boldsymbol{\zeta}))$. We assume:
    \begin{enumerate}
        \item There exists $L_{\mathbf{U}}^{\pi}<\infty$ such that for all policy profiles $\{\pi^i\},\{\tilde{\pi}^i\}$,
        $$\bigl\|\mathbf{U}_{\text{true}}(\cdot,\{\pi^i\}) - \mathbf{U}_{\text{true}}(\cdot,\{\tilde{\pi}^i\})\bigr\|_{L^\infty(\mathcal{X})} \;\leq\; L_{\mathbf{U}}^{\pi}\;\bigl\|\{\pi^i\}-\{\tilde{\pi}^i\}\bigr\|_{\Pi},$$
        where $\|\cdot\|_{\Pi}$ is any fixed norm on $\Pi^N$ (e.g.\ the supremum over states of the $L^1$-distance of the induced action distributions).

        \item There exists $L_{\mathcal{B}}<\infty$ such that
        $$\bigl\|\mathcal{B}(\boldsymbol{\zeta}_1)-\mathcal{B}(\boldsymbol{\zeta}_2)\bigr\|_{\Pi} \;\leq\; L_{\mathcal{B}}\;\|\boldsymbol{\zeta}_1-\boldsymbol{\zeta}_2\|, \qquad \forall\,\boldsymbol{\zeta}_1,\boldsymbol{\zeta}_2\in\mathcal{Z}.$$
        Now define $$L_f^{\boldsymbol{\zeta}} \;\coloneqq\; L_{\mathbf{U}}^{\pi}\cdot L_{\mathcal{B}} \;+\; L_{\mathbf{U}}^{{\zeta}_{\text{direct}}},$$ where $L_{\mathbf{U}}^{{\zeta}_{\text{direct}}}$ accounts for any residual $\zeta$-dependence of $\mathbf{U}_{\text{true}}$ not mediated through $\mathcal{B}$ (e.g.\ the $\zeta$-dependence of the state distribution $\mu^*$). Then
        $$\bigl\|\mathbf{u}(\cdot,\boldsymbol{\zeta}_1)-\mathbf{u}(\cdot,\boldsymbol{\zeta}_2)\bigr\|_{L^\infty} \;\leq\; L_f^{\boldsymbol{\zeta}}\;\|\boldsymbol{\zeta}_1-\boldsymbol{\zeta}_2\|.$$
        
        \item The gate $m_\xi$ is Lipschitz in $\boldsymbol{\zeta}$ with constant $L_\beta$, $\|f_\psi(\cdot,\cdot)\|\le F$, and $\mathbf{u}\in C^1(\mathcal{X}\times\mathcal{Z})$.
    \end{enumerate}
    \item \textbf{Lipschitz $\mathcal{M}$:} The moment extraction function $\mathcal{M}$ is Lipschitz from $(\mathcal{P}(\mathcal{X}),\|\cdot\|_{\mathrm{TV}})$ to $(\mathcal{Z},\|\cdot\|)$ with constant $L_{\mathrm{mom}}$.
    \item \textbf{Uniform Diffusion:} The matrix $\mathbf{D}$ is constant in $\bm{\alpha}$, time, and $\boldsymbol{\zeta}$, symmetric, and satisfies
    \[
        \mathbf{D}\succeq\sigma_{\min}^2\mathbf{I},
        \qquad \text{where } \sigma_{\min}>0.
    \]
    \item \textbf{Gate Boundedness:} The confidence gate is strictly bounded such that $0<\beta(\boldsymbol{\zeta})\leq\beta_{\max}<1$. 
    \item \textbf{Uniform diffusion dominance:} Define
    \begin{equation}
    \begin{split}
        c_{\mathcal{X}}&=\frac{\operatorname{diam}(\mathcal{X})}{\pi},\\
        a_0&=\sigma_{\min}^2-\beta_{\max}Fc_{\mathcal{X}}>0.
    \end{split}
    \label{eq:rev_dominance}
    \end{equation}
    That is, the drift is sufficiently small, or the diffusion is sufficiently large.
\end{enumerate}
\end{assumption}
    
\begin{lemma}
\label{lem:rev_stationarity}
Under the assumptions above, the following hold uniformly in $\boldsymbol{\zeta}$.
\begin{enumerate}
    \item The effective drift satisfies a one-sided Lipschitz bound 
    \[(\bm{\alpha}_1-\bm{\alpha}_2)^\top
        \bigl(\mathbf{u}(\bm{\alpha}_1,\boldsymbol{\zeta})
        -\mathbf{u}(\bm{\alpha}_2,\boldsymbol{\zeta})\bigr) \leq\beta_{\max}L_f^{\bm{\alpha}}
        \|\bm{\alpha}_1-\bm{\alpha}_2\|^2.\]

    \item The reflected diffusion admits a unique invariant probability measure $P^*_{\boldsymbol{\zeta}}$. Its density belongs to $H^1(\mathcal{X})$, is positive almost everywhere, integrates to one, and satisfies
    \begin{equation}
        \|P^*_{\boldsymbol{\zeta}}\|_2
        \leq\frac{1}{\sqrt{|\mathcal{X}|}}
        \left[1+\left(\frac{\beta_{\max}Fc_{\mathcal{X}}}{a_0}\right)^2\right]^{1/2}.
        \label{eq:rev_density_bound}
    \end{equation}
    \item For every initial probability density $P_0\in L^2(\mathcal{X})$, the solution $P_t$ of Eq.~\eqref{eq:rev_noflux} satisfies
    \begin{equation}
        \|P_t-P^*_{\boldsymbol{\zeta}}\|_2
        \leq e^{-\lambda_0t}\|P_0-P^*_{\boldsymbol{\zeta}}\|_2,
        \label{eq:rev_decay}
    \end{equation}
    where
    \begin{equation}
        \lambda_0=\frac{a_0}{c_{\mathcal{X}}^2}(>0)
        =\frac{\pi^2\sigma_{\min}^2}{\operatorname{diam}(\mathcal{X})^2}
        -\frac{\pi\beta_{\max}F}{\operatorname{diam}(\mathcal{X})}.
    \label{eq:rev_gap}
    \end{equation}
    More precisely, the $L^2(\mathcal{X})$ realization of $\mathcal{L}_{\boldsymbol{\zeta}}$ has a simple eigenvalue $0$, and all its other spectral values $z$ satisfy $\operatorname{Re}z\leq-\lambda_0$. Thus the spectral gap of $\mathcal{L}_{\boldsymbol{\zeta}}$, $\lambda$, satisfies $\lambda\geq\lambda_0$.

    \item The stationary law satisfies
    \begin{equation}
        \|P^*_{\boldsymbol{\zeta}_1}-P^*_{\boldsymbol{\zeta}_2}\|_{TV}
        \leq\frac{C_{\text{stab}}}{\sigma_{\min}^2}
        \left(\beta_{\max}L_f^{\boldsymbol{\zeta}}+\frac{FL_\beta}{4}\right)
        \|\boldsymbol{\zeta}_1-\boldsymbol{\zeta}_2\|,
        \label{eq:rev_sensitivity}
    \end{equation}
    where the stability constant $C_{\text{stab}}$ is
    \begin{equation}
        C_{\text{stab}}=\frac{\sigma_{\min}^2c_{\mathcal{X}}}{2a_0}
        \left[1+\left(\frac{\beta_{\max}Fc_{\mathcal{X}}}{a_0}\right)^2\right]^{1/2}.
        \label{eq:rev_stability_constant}
    \end{equation}
    The constant $L_f^{\boldsymbol{\zeta}}$ in this bound is the {\em composite} Lipschitz constant defined in Assumption~\ref{ass:reg_dynamics}(2)(b), which incorporates the sensitivity of the best-response map $\mathcal{B}$ and the policy-to-drift sensitivity (Assumption~\ref{ass:reg_dynamics}(2)(a)).
\end{enumerate}
\end{lemma}

Next, we define a Moment-Consistency Operator:
\begin{definition}
\label{def:operator_decomposition}
The Moment-Consistency Operator $\mathcal{T}: \mathcal{Z} \to \mathcal{Z}$ is the composition $\mathcal{T} = \mathcal{M} \circ \mathcal{S}$ 
where,
\begin{enumerate}
    \item \textbf{Stationary Density Map} $\mathcal{S}: \mathcal{Z} \to \mathcal{P}(\mathcal{X})$, which assigns to each $\zeta$ its unique invariant density $P^*$ under the associated Fokker-Planck operator with drift $\mathbf{u}(\cdot,\boldsymbol{\zeta})$ (which encodes the best-response profile $\mathcal{B}(\boldsymbol{\zeta})$ as given in Assumption~\ref{ass:reg_dynamics}(2)). By Lemma~\ref{lem:rev_stationarity}, $\mathcal{S}$ is well-defined and Lipschitz in TV norm.
    \item \textbf{Moment Extraction Functional} $\mathcal{M}: \mathcal{P}(\mathcal{X}) \to \mathcal{Z}$, as defined earlier. 
    By Assumption~\ref{ass:reg_dynamics}(3), $\mathcal{M}$ is Lipschitz on densities with constant $L_{\text{mom}}$.
\end{enumerate}
\end{definition}
Theorem~\ref{thm:mmne_existence} establishes the existence 
of the MMNE via contraction property of this operator. 

\begin{theorem}
\label{thm:mmne_existence}
Let $\mathcal{T}: \mathcal{Z} \to \mathcal{Z}$ be the Moment-Consistency Operator (Def.~\ref{def:operator_decomposition}) where the drift is determined by the best-response policies to $\boldsymbol{\zeta}$. Under Assumption~\ref{ass:reg_dynamics}, if the confidence gate satisfies
\begin{equation}
    0 <\beta_{\max} < \left(\frac{\sigma^2_{\min}}{C_{\text{stab}}L_{\text{mom}}}-\frac{FL_{\beta}}{4}\right)/L_f^{\zeta}
    \label{eq:gate_condition}
\end{equation}
then $\mathcal{T}$ is a strict contraction mapping with constant $\gamma_\beta < 1$. Consequently, there exists a unique fixed point $\boldsymbol{\zeta}^* = \mathcal{T}(\boldsymbol{\zeta}^*)$, and the corresponding policy profile and density constitute an MMNE.
\end{theorem}

Next we relate MMNE to existing equilibrium concepts MFNE (Def.~\ref{def:mfne}) and DMFE (Def.~\ref{def:dmfe}), under the following additional assumptions: 

\begin{assumption}
\label{ass:meanfield_reduction}
For each of the native MFNE (MFG) and DMFE (DMFG) settings separately, we assume the following:
\begin{enumerate}
    \item \textbf{Lossless moment encoding:} There is a fixed injective map $\mathcal{H}$ from the admissible native population fields into $\mathcal{Z}$. 
    In the MFG setting with homogeneous action spaces, its argument is $\bar{\mathbf{a}}$; in the DMFG setting with heterogeneous action spaces, its argument is the true mean-field state $\mu_a$. Its output has the mean--covariance form in Eq.~\ref{eq:macro_summary}. This requires only an admissible family of native fields that is identifiable from these moments.

    \item \textbf{Preservation of reward and transition: }There exist reward and transition functions $\tilde{R}^i$ and $\tilde{T}$ of the form:
$$R^i(s, a^i, \bar{\mathbf{a}}) = \tilde{R}^i(s, a^i, \mathcal{H}(\bar{\mathbf{a}})), \quad T(s, a^i, \bar{\mathbf{a}}) = \tilde{T}(s, a^i, \mathcal{H}(\bar{\mathbf{a}}));$$
$$R^i(s, a^i, \mu_a) = \tilde{R}^i(s, a^i, \mathcal{H}(\mu_a)), \quad T(s, a^i, \mu_a) = \tilde{T}(s, a^i, \mathcal{H}(\mu_a)).$$
That is, any dependence of the game on the population field is mediated entirely through the moment summary.

    \item \textbf{Exact calibration:} For every $\boldsymbol{\zeta}\in\mathcal{Z}$ of the form $\boldsymbol{\zeta}=\mathcal{H}(\bar{\mathbf{a}})$ (MFNE) or $\boldsymbol{\zeta}=\mathcal{H}(\mu_a)$ (DMFE), let $\{\pi^i\}=\mathcal{B}(\boldsymbol{\zeta})$ be the best-response profile, and let $\bar{\mathbf{a}}'$ or $\mu_a'$ be the population field regenerated by $\{\pi^i\}$ in the native game:
    \begin{align*}
        \bar{\mathbf{a}}'
        =\frac1N\sum_{i=1}^N
          \mathbb{E}_{s\sim\mu^*,\,a^i\sim\pi^i}[a^i],\quad
        \mu_a^\prime=\Psi(\{\pi^i\}).
    \end{align*}
    The signature dynamics used by $\mathcal{S}$ satisfy
    \begin{align*}
        \mathcal{M}(\mathcal{S}(\mathcal{H}(\bar{\mathbf{a}})))
        &=\mathcal{H}(\bar{\mathbf{a}}')
        &&\text{(MFNE)},\\
        \mathcal{M}(\mathcal{S}(\mathcal{H}(\mu_a)))
        &=\mathcal{H}(\mu_a^{\prime})
        &&\text{(DMFE)}.
    \end{align*}
    That is, for every best-response selection (if nonunique) at the encoded field $\boldsymbol{\zeta}$, the stationary moments of $\mathcal{S}(\boldsymbol{\zeta})$ coincide with the moment-encoding of the natively regenerated field.
\end{enumerate}
\end{assumption}

Theorem~\ref{thm:meanfield_special_cases} (proof in Appendix~\ref{sec:app_meanfield_special_cases}) shows that MFNE and DMFE are precisely MMNEs restricted to their respective represented native-field families.
\begin{theorem}
\label{thm:meanfield_special_cases}
Under Assumptions~\ref{ass:reg_dynamics} and~\ref{ass:meanfield_reduction}, the following hold:
\begin{enumerate}
    \item In MFGs, $(\{\pi^{i,*}\},\bar{\mathbf{a}}^*)$ is an MFNE (Def.~\ref{def:mfne}) iff
    $(\{\pi^{i,*}\},\mathcal{H}(\bar{\mathbf{a}}^*))$ is an MMNE (Def.~\ref{def:mmne}).
    \item In DMFGs, 
    $(\{\pi^{i,*}\},\mu_a)$ is a DMFE (Def.~\ref{def:dmfe}) iff
    $(\{\pi^{i,*}\},\mathcal{H}(\mu_a))$ is an MMNE (Def.~\ref{def:mmne}).
\end{enumerate}
\end{theorem}

Next, we turn to developing a method for decentralized learning by estimating and tracking $P_t(\bm{\alpha})$, and approximating the $\mathcal{T}$ operator (Def.~\ref{def:operator_decomposition}) in a decentralized manner, when rewards moments are observed instead of the mean-field distributions.  

\section{Value Anchored Particle Filtering}
Each agent $i$ estimates the population density $P_t(\bm{\alpha})$ using a particle system and learns the drift/confidence fields from local observations. To prevent open-loop divergence and respect bounded state manifolds, we employ likelihood-based importance weighting instead of linear Kalman corrections.

\paragraph{Particle Prediction.} Agent $i$ maintains $K$ particles $\{\bm{\alpha}^{(k)}_t\}_{k=1}^K \subset \mathbb{R}^{d_V}$ approximating $P_t(\bm{\alpha})$. Given the empirical summary $\hat{\boldsymbol{\zeta}}_t$, particles are propagated via the 
the discretized SDE associated with Eq.~\ref{eq:fokker_planck}:
\begin{align}
\bm{\alpha}^{(k)}_{t|t-1} = \bm{\alpha}^{(k)}_{t-1|t-1} &+ \beta_{t-1} f_\psi\!\left(\bm{\alpha}^{(k)}_{t-1|t-1}, \hat{\boldsymbol{\zeta}}_{t-1|t-1}\right) \Delta t \nonumber \\
&+ \sqrt{2\Delta t}\, \mathbf{D}^{1/2} \boldsymbol{\xi}^{(k)}_t,
\label{eq:sde_prediction}
\end{align}
where $\boldsymbol{\xi}^{(k)}_t \sim \mathcal{N}(\mathbf{0}, \mathbf{I}_{d_V})$ and $\Delta t=1$. The empirical moments and predicted $\zeta$ are computed as:
\begin{align}
\hat{\bar{\bm{\alpha}}}_{t|\cdot} & = \sum_{k=1}^K w^{(k)}_{t|\cdot} \bm{\alpha}^{(k)}_{t|\cdot}, \nonumber \\
\hat{\mathbf{C}}_{t|\cdot} & = \sum_{k=1}^K w^{(k)}_{t|\cdot} \left(\bm{\alpha}^{(k)}_{t|\cdot} - \hat{\bar{\bm{\alpha}}}_{t|\cdot}\right)\left(\bm{\alpha}^{(k)}_{t|\cdot} - \hat{\bar{\bm{\alpha}}}_{t|\cdot}\right)^\top, \nonumber \\
\hat{\boldsymbol{\zeta}}_{t|t-1} & = \begin{bmatrix} \hat{\bar{\bm{\alpha}}}_{t|t-1} \\ \text{vec}(\hat{\mathbf{C}}_{t|t-1}) \end{bmatrix},
\label{eq:particle_moments}
\end{align}
where $w^{(k)}_{t|\cdot}$ denotes the normalized importance weights at the current filter stage. The predictive macro-state $\hat{\boldsymbol{\zeta}}_{t|t-1}$ conditions the drift using weights carried from the posterior update at $t-1$ (i.e., $w^{(k)}_{t-1|t-1}$), while $\hat{\boldsymbol{\zeta}}_{t|t}$ uses the weights $\{w^{(k)}_t\}$ updated in the correction stage. 

\paragraph{Support Alignment and Empirical Seeding.} 
To ensure that $\{\bm{\alpha}^{(k)}_t\}$ and $\bm{\alpha}^i_t$ share distributional support for all $i$, we replace a fraction $\rho \in (0,1)$ of particles at intervals with an agent's current signature perturbed by isotropic noise:
\begin{equation}
\bm{\alpha}^{(k)}_{t} \gets \left(\bm{\alpha}^i_t + \sqrt{2\sigma_{\text{seed}}^2 \Delta t}\, \boldsymbol{\xi}^{(k)}_t\right), \quad \forall k \in \mathcal{K}_{\text{reseed}},
\label{eq:reseed}
\end{equation}
where $\mathcal{K}_{\text{reseed}} \subset \{1,\dots,K\}$ is a uniformly sampled index set of size $\lceil \rho K \rceil$. This anchoring ensures the drift network $f_\psi$ is trained and evaluated on overlapping supports, preventing distributional mismatch while preserving the ensemble's ability to explore population diversity through diffusion $\mathbf{D}$. 

\paragraph{Drift and Confidence Learning.} The agent observes its own signature trajectory $\bm{\alpha}^i_t$ and computes the empirical drift $\widehat{\dot{\bm{\alpha}}}^i_t = (\bm{\alpha}^i_{t} - \bm{\alpha}^i_{t-\Delta t})/\Delta t$, with $\Delta t=1$. Under the assumption\footnote{Violation of this assumption has a downstream effect on the empirical reward moments which are used in the correction stage to undo the impact of this violation via end-to-end gradient propagation.} that $\dot{\bm{\alpha}}_t\approx \widehat{\dot{\bm{\alpha}}}^i_t$, it trains $f_\psi$ and $m_\xi$ by minimizing:
\begin{align}
\mathcal{L}_{\text{dyn}}(\psi, \xi) =& ~\mathbb{E}_{t \sim \text{buffer}}\!\bigg[ \left\| \beta_{t-1} f_\psi\!\left(\bm{\alpha}^i_{t-1}, \hat{\boldsymbol{\zeta}}_{t-1|t-1}\right) - \widehat{\dot{\bm{\alpha}}}^i_{t} \right\|_2^2 \nonumber \\
&+ \lambda_{\text{conf}} \left[ \beta_{t-1} \right] \bigg] 
\label{eq:loss_drift}
\end{align}
where $\lambda_{\text{conf}} > 0$ is a weighting coefficient for the last component that penalizes the gate from trivially converging to $\beta_t \approx 1$, preserving uncertainty-aware drift scaling and preventing over-reliance on the learned dynamics model, especially  when macroscopic novelty is present (e.g., unseen opponents during post-training evaluations). 

\begin{figure*}[!tbh]
        \centering
        \includegraphics[width=\linewidth]{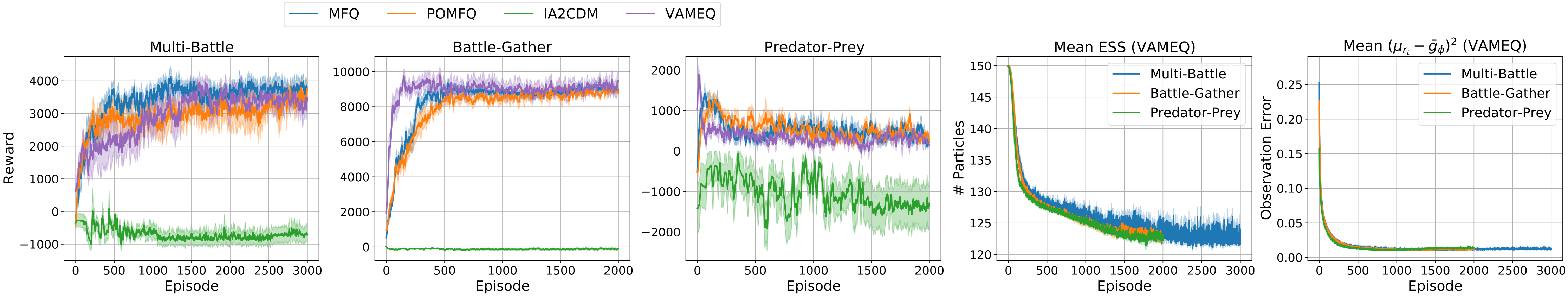}
        \caption{(Experiment 1) Self-play training for baselines and \vc~in three environments. Also shown are mean ESS and observation errors of \vc. Mean and standard errors are reported from 6 independent trials in each.}
        \label{fig:training_runs}
\end{figure*}

\paragraph{Empirical Reward Moments.} 
Once actions are selected according to $\pi^i(\cdot|s^i_t, \hat{\boldsymbol{\zeta}}_{t|t-1})$ and executed, the agents receive rewards, whose mean and variance $\mathbf{y}_t=[\mu_{r_t}, \sigma^2_{r_t}]$ are observed by all agents. The observation mapping $g_\phi$ maps the set of predicted particles to rewards, $g_\phi(\bm{\alpha}^{(k)}_{t|t-1})$, whose moments are compared to the empirically observed $\mathbf{y}_t$. It is trained concurrently via:
\begin{align}
\bar{g}_\phi &= \sum_k w_{t-1}^{(k)}\cdot g_\phi(\bm{\alpha}^{(k)}_{t|t-1}); ~~ \quad \nu = 1-\sum_k (w_{t-1}^{(k)})^2  \nonumber\\
\tilde{g}_\phi &= \sum_k w_{t-1}^{(k)}\cdot \left( g_\phi(\bm{\alpha}^{(k)}_{t|t-1})-\bar{g}_\phi\right)^2 \nonumber \\
\mathcal{L}_{\text{obs}}(\phi) &= \mathbb{E}_{t \sim \text{buffer}}\!\bigg[ \left( \mu_{r_t}-\bar{g}_\phi\right)^2 
+ \left( \sigma_{r_t}^2-\frac{\tilde{g}_\phi}{\nu}\right)^2\bigg].
\label{eq:loss_obs}
\end{align}

Note that the gradients from $\mathcal{L}_{\text{obs}}$ flow back all the way to $f_\psi$ via Eq.~\ref{eq:sde_prediction} and end-to-end training. 

\paragraph{Likelihood-Based Correction.}
The agent computes per-particle importance weights proportional to the observation likelihood:
\begin{align}
\tilde{w}^{(k)}_t &= w^{(k)}_{t-1}\cdot\exp\!\left(-\frac{1}{2\sigma^2_{r_t}} ( \mu_{r_t} - g_\phi(\bm{\alpha}^{(k)}_{t|t-1}))^2\right), \nonumber \\ 
w^{(k)}_t &= \frac{\tilde{w}^{(k)}_t}{\sum_{j=1}^K \tilde{w}^{(j)}_t}.
\label{eq:particle_weights}
\end{align}
To correct weight degeneracy, we compute the effective sample size $\text{ESS}_t = 1 / \sum_{k=1}^K (w^{(k)}_t)^2$. If $\text{ESS}_t < \eta K$ for a threshold $\eta \in (0,1)$, particles are resampled with replacement according to $\{w^{(k)}_t\}$, and weights are reset to $1/K$. The corrected particles are denoted $\{\bm{\alpha}^{(k)}_{t|t}\}_{k=1}^K$ which yield $\hat{\boldsymbol{\zeta}}_{t|t}$ and the critic invocation $Q^i(s^i_t, a^i_t, \hat{\boldsymbol{\zeta}}_{t|t}; \mathbf{w}^i_t)$.

We call our decentralized Q-learning based realization of VAME algorithm \vc; the architecture is shown in Fig.~\ref{fig:architecture} and the detailed pseudocode in Alg.~\ref{alg:me_marl}. 

\begin{algorithm}[htb]
\caption{Value Anchored Modeling with Master Equation \& Q-learning (\vc)}
\label{alg:me_marl}
\begin{algorithmic}[1]
\Require Projection $\mathcal{E}$, diffusion $\mathbf{D} \in \mathbb{R}^{d_V \times d_V}$, 
resampling threshold $\eta$, particle count $K$, learning rates, 
horizon $T$.
\State Initialize policy/value parameters $\mathbf{w}^i_0$, drift network $\psi_0$, confidence gate $\xi_0$, observation network $\phi_0$, seed particles $\{\bm{\alpha}^{(k)}_0\}_{k=1}^K$, calculate $\hat{\boldsymbol{\zeta}}_{0|0}$ and 
weights $\{w^{(k)}_0\}_{k=1}^K \gets 1/K$.
\For{episode $e = 1, \dots, E$}
    \State Sample initial state $s^i_0$ and initialize $\bm{\alpha}^i_0$ via fixed projection $\mathcal{E}^i$.
    \For{step $t = 1, \dots, T$}
        \State Reseed (with probability): sample $\mathcal{K}_{\text{reseed}}$, update $\{\bm{\alpha}^{(k)}_{t-1|t-1}\}_{k \in \mathcal{K}_{\text{reseed}}}$ via Eq.~\ref{eq:reseed}.
        \State Compute confidence for particle set, $\beta_{t-1} \gets \sigma(m_\xi(\hat{\boldsymbol{\zeta}}_{t-1|t-1}))$.
        \State $\forall k$, compute drift $f_\psi(\bm{\alpha}^{(k)}_{t-1|t-1},\hat{\boldsymbol{\zeta}}_{t-1|t-1})$
        \State Predict particles: $\bm{\alpha}^{(k)}_{t|t-1}$ via Eq.~\ref{eq:sde_prediction}.
        \State Compute moments $\hat{\bar{\bm{\alpha}}}_{t|t-1}, \hat{\mathbf{C}}_{t|t-1}$ and $\hat{\boldsymbol{\zeta}}_{t|t-1}$ via Eq.~\ref{eq:particle_moments} 
        \State Select action $a^i_t \sim \pi^i(\cdot|s^i_t, \hat{\boldsymbol{\zeta}}_{t|t-1}; \mathbf{w}^i_t)$. 
        Compute $\bm{\alpha}^i_{t}$ via $\mathcal{E}^i$.
        \State Compute empirical drift $\widehat{\dot{\bm{\alpha}}}^i_t \gets (\bm{\alpha}^i_{t} - \bm{\alpha}^i_{t-1})$.
        \State Execute $a^i_t$, observe $r^i_t, s^i_{t+1}$.
        \State Update networks: $\psi, \xi \gets$ Eq.~\ref{eq:loss_drift}.
        \State Receive $\mathbf{y}_t=[\mu_{r_t}, \sigma^2_{r_t}]$. Update network: $\phi \gets$ Eq.~\ref{eq:loss_obs}. Compute correction weights $\{w^{(k)}_t\}$ via Eq.~\ref{eq:particle_weights}.
        \State Compute $\text{ESS}_t \gets 1 / \sum_{k=1}^K (w^{(k)}_t)^2$. 
        \If{$\text{ESS}_t \ge \eta K$} Set $\bm{\alpha}^{(k)}_{t|t} \gets \bm{\alpha}^{(k)}_{t|t-1}$ with weights $\{w_t^{(k)}\}$.
        \Else 
        \State Resample $\{\bm{\alpha}^{(k)}_{t|t}\}$ and reset $\{w^{(k)}_t\} \gets 1/K$; 
        \EndIf
        \State Update critic $Q^i(s^i_t, a^i_t, \hat{\boldsymbol{\zeta}}_{t|t}; \mathbf{w}^i_t)$ and parameters $\mathbf{w}^i_t$ using RL objective $J^i$.
    \EndFor
\EndFor
\end{algorithmic}
\end{algorithm}

\section{Experimental Analysis}
For experimental evaluation of \vc, we use three environments: {\bf Multi-Battle}, {\bf Battle-Gather} and {\bf Predator-Prey} built within the MAgent framework~\cite{Zheng18:Magent,Subramanian21:Partially} (sizes shown in Table~\ref{tab:domain_sizes}, Appendix~\ref{sec:app_implementation}), for all experiments in this paper. These environments feature distance based partial observability of local states and mean actions, with dynamic neighborhoods as agents move and/or die. While \vc~preserves the partial observability of local states, it does not observe mean actions and we do not restrict the visibility of reward moments $\mathbf{y}_t$ during training (this is left for a future extended evaluation). We run 3000 training episodes for Multi-Battle, 2000 episodes for Battle-Gather and Predator-Prey, and repeat each trial with 6 independent random seeds. All experiments were conducted on 2x Intel Xeon 6248R CPUs (3.00GHz each) running Ubuntu 24.04, with up to 4 threads allowed for each training/test run and utilizing no more than 0.5 GB RAM for any run. More details of our experimental settings are provided in Appendix~\ref{sec:app_implementation} for reproducibility. For comparative analysis, we use three baselines: {\bf MFQ}, {\bf POMFQ} and {\bf IA2CDM}.

\begin{table*}[!thb]
    \small{
\centering
\caption{(Experiment 3, Tests 1, 2) Percentage win rates of \vc~(trained with $P(\mathbf{y}_t)=1.0$) by environment/opponent and $P(\mathbf{y}_t)$ values. Rates are shown as mean $\pm$ std and $p$-values from one-sample $t$-test against 50\% (null = no advantage)
are shown in parentheses. Cells that are significant at the 95\% level are also highlighted in light green. Gray columns show the p-values from paired t-test between $P(\mathbf{y}_t)=0$, $P(\mathbf{y}_t)=0.5$ and between $P(\mathbf{y}_t)=0.5$, $P(\mathbf{y}_t)=1.0$. Among these, the ones significant at the 95\% level are highlighted in yellow.}
\begin{tabular}{|l|l|c|>{\columncolor{lightgray}}c|c|>{\columncolor{lightgray}}c|c|}
\hline
Environment & Opponent & $P(\mathbf{y}_t)=0$ & $-p-$ & $P(\mathbf{y}_t)=0.5$ & $-p-$ & $P(\mathbf{y}_t)=1.0$ \\
\hline\hline
\multirow{3}{*}{\shortstack[c]{Multi-Battle}} & \shortstack[c]{MFQ} & \colorbox{green!20}{\shortstack[c]{66.42 $\pm$ 10.93 (0.014)}} & 0.523 & \colorbox{green!20}{\shortstack[c]{70.92 $\pm$ 12.54 (0.009)}} & 0.944 &\colorbox{green!20}{\shortstack[c]{70.33 $\pm$ 15.26 (0.022)}} \\ 
\cline{2-7}
 & \shortstack[c]{POMFQ} & \shortstack[c]{55.83 $\pm$ 30.91 (0.663)} & 0.630 & \shortstack[c]{64.00 $\pm$ 25.78 (0.241)} & 0.851 & \shortstack[c]{66.67 $\pm$ 21.90 (0.121)} \\ 
\cline{2-7}
 & \shortstack[c]{IA2CDM} & \colorbox{green!20}{\shortstack[c]{77.75 $\pm$ 18.43 (0.014)}} & 0.774 & \colorbox{green!20}{\shortstack[c]{74.33 $\pm$ 21.63 (0.040)}} & 0.718 & \shortstack[c]{68.92 $\pm$ 28.27 (0.162)} \\ 
\hline
\multirow{3}{*}{\shortstack[c]{Battle-Gather}} & \shortstack[c]{MFQ} & \shortstack[c]{62.00 $\pm$ 19.01 (0.183)} & 0.987 & \shortstack[c]{62.17 $\pm$ 16.58 (0.132)} & 0.954 & \shortstack[c]{61.58 $\pm$ 17.86 (0.173)} \\ 
\cline{2-7}
 & \shortstack[c]{POMFQ} & \shortstack[c]{65.17 $\pm$ 30.56 (0.278)} & 0.974 & \shortstack[c]{65.75 $\pm$ 30.16 (0.257)} & 0.988 & \shortstack[c]{66.00 $\pm$ 28.71 (0.230)} \\ 
\cline{2-7}
 & \shortstack[c]{IA2CDM} & \shortstack[c]{75.50 $\pm$ 26.53 (0.065)} & 0.960 & \shortstack[c]{76.25 $\pm$ 25.18 (0.051)} & 0.991 &\shortstack[c]{76.08 $\pm$ 25.48 (0.054)} \\ 
\hline
\multirow{3}{*}{\shortstack[c]{Predator-Prey}} & \shortstack[c]{MFQ} & \shortstack[c]{55.75 $\pm$ 13.76 (0.353)} & \colorbox{yellow!20}{0.001} & \colorbox{green!20}{\shortstack[c]{98.25 $\pm$ 1.64 ($<10^{-4}$)}} & 0.673 & \colorbox{green!20}{\shortstack[c]{97.67 $\pm$ 2.82 ($<10^{-4}$)}} \\ 
\cline{2-7}
 & \shortstack[c]{POMFQ} & \colorbox{green!20}{\shortstack[c]{61.33 $\pm$ 10.45 (0.045)}} & \colorbox{yellow!20}{$<10^{-4}$} & \colorbox{green!20}{\shortstack[c]{94.67 $\pm$ 11.13 ($<10^{-4}$)}} & 0.899 & \colorbox{green!20}{\shortstack[c]{93.92 $\pm$ 8.85 ($<10^{-4}$)}} \\ 
\cline{2-7}
 & \shortstack[c]{IA2CDM} & \colorbox{green!20}{\shortstack[c]{91.92 $\pm$ 12.52 ($<10^{-4}$)}} & 0.272 & \colorbox{green!20}{\shortstack[c]{98.25 $\pm$ 1.57 ($<10^{-4}$)}} & 0.119 & \colorbox{green!20}{\shortstack[c]{96.00 $\pm$ 2.74 ($<10^{-4}$)}} \\ 
\hline
\end{tabular}
\label{tab:test_runs}}
\end{table*}

\paragraph{Experiment 1. }In the featured mean-field games, if \vc~is able to track the population density effectively, then the theoretical analyses in Sec.~\ref{sec:theoretical_results}
suggest that one might expect it to learn policies of similar value in self-play as other MFRL algorithms that are known to converge to neighborhoods of MFNE. While MFQ and POMFQ have this property, it is unproven for IA2CDM although experiments indicated that it may also have this property~\citep{He24:Modeling}. Hence in our first experiment, we compare the self-play training outcome of \vc~with self-play training outcomes of the above baselines.

\begin{figure}[!ht]
        \centering
        \includegraphics[width=\linewidth]{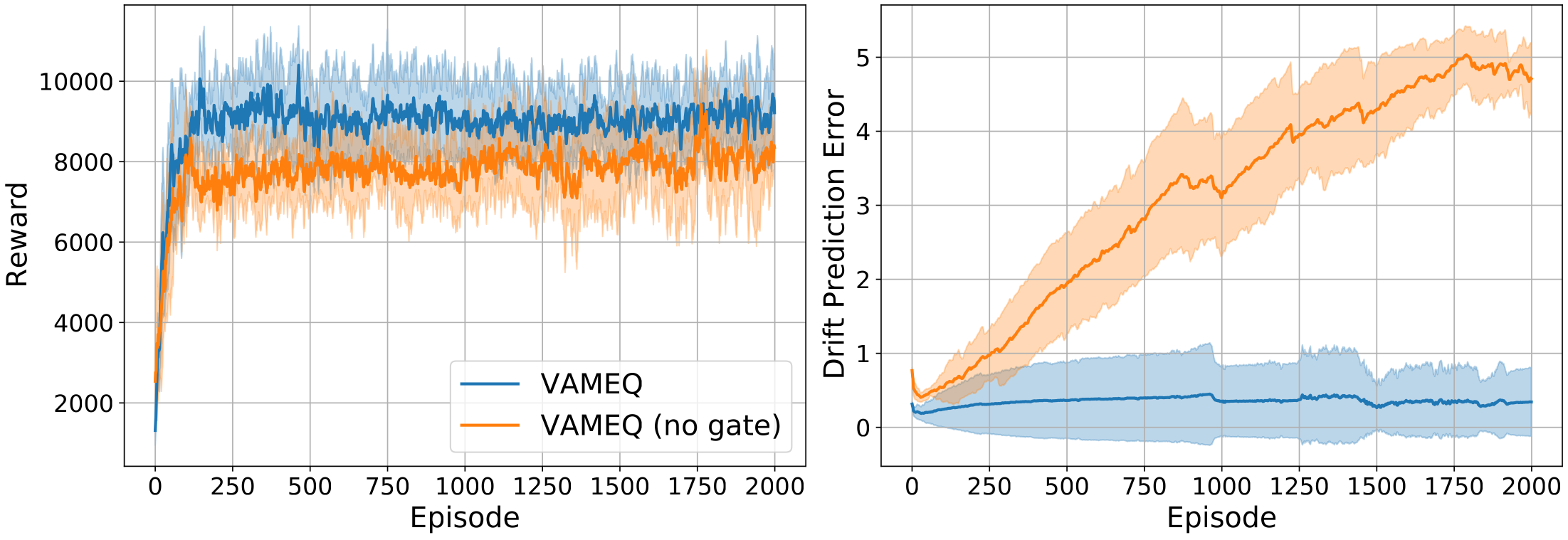}
        \caption{(Experiment 2) Self-play training performance (episode rewards and drift prediction error) of \vc~in Battle-Gather, with and without the confidence gate $m_\xi$. Mean and standard deviations from 6 independent trials.}
        \label{fig:ablation_runs}
\end{figure}

Fig.~\ref{fig:training_runs} (left three) show the result of this experiment. We find \vc~converges to similar valued policies as MFQ and POMFQ, confirming the main hypothesis behind this experiment. Interestingly, in all three environments IA2CDM appears to encounter some sort of degeneracy at various points and converge to a highly suboptimal policy in each case. This finding is consistent with MFAC in~\cite{Subramanian21:Partially}, and may be a general limitation of actor-critic methods in these environments, albeit starker in IA2CDM. Fig.~\ref{fig:training_runs} (right two) plots further evaluate the performance of \vc's filters and observation model $g_\phi$. Each filter has a max. 150 particles with $\eta=0.65$, which yields $\eta K\approx 97$ as the trigger for resampling. We see that \vc's mean ESS remains well above that limit, indicating healthy filters throughout training. Additionally, the low observation errors at the end of the training pipeline suggests that \vc's neural architecture may effectively approximate what underscores the filter's predictive power; that the learned mapping $g_\phi$ effectively captures the correlation between the latent signature distribution and aggregate rewards, even without explicit supervision on mean agent behaviors. This suggests that value-based signals can implicitly encode structural information about the joint action space, bypassing the need for agents to decode private actions directly. It would be interesting to further evaluate this conjecture in sparse reward settings.

\begin{table*}[hbt]
\centering
\caption{(Experiment 3, Test 3) Independent win-rate comparison 
of best \vc~policy with best POMFQ policy, each paired against 6 policies of the same opponent. Each cell shows the mean win rate of both algorithms (\vc/POMFQ) followed by the Welch $t$-test paired $p$-value in parentheses. The algorithm with the significantly higher win rate is in bold, starred at $^\ast p<0.05$, $^{\ast\ast}p<0.01$, $^{\ast\ast\ast}p<0.001$; no bold means no significant difference. Win rate = cumulative main-side (i.e., \vc~and POMFQ) wins over 200 rounds per run against each opponent.}
\label{tab:vcmeq_vs_pomfq}
\begin{tabular}{llccc}
\toprule
Environment & Opponent & $P(\mathbf{y}_t)=0.0$ & $P(\mathbf{y}_t)=0.5$ & $P(\mathbf{y}_t)=1.0$ \\
\midrule
\multirow{3}{*}{Multi-Battle} & MFQ & 0.66/0.48 (0.182) & 0.71/0.48 (0.113) & 0.70/0.48 (0.128) \\
& IA2CDM & 0.78/0.83 (0.779) & 0.74/0.83 (0.655) & 0.69/0.83 (0.502) \\
\midrule
\multirow{3}{*}{Battle-Gather} & MFQ & 0.62/0.62 (0.995) & 0.62/0.62 (0.983) & 0.62/0.62 (0.978) \\
& IA2CDM & 0.76/0.98 (0.094) & 0.76/0.98 (0.089) & 0.76/0.98 (0.090) \\
\midrule
\multirow{3}{*}{Predator-Prey} & MFQ & 0.56/0.35 (0.080) & \textbf{0.98}/0.35 ($0.001^{\ast\ast\ast}$) & \textbf{0.98}/0.35 ($0.001^{\ast\ast\ast}$) \\
& IA2CDM & 0.92/0.98 (0.317) & 0.98/0.98 (0.841) & 0.96/0.98 (0.426) \\
\bottomrule
\end{tabular}
\end{table*}

\paragraph{Experiment 2.} While the confidence gate $m_\xi$ plays a critical role in the theoretical 
analyses, especially Theorem~\ref{thm:mmne_existence} (Eq.~\ref{eq:gate_condition}), it is unclear to what extent it is required in practice. The second experiment is designed to evaluate this. We conduct parallel self-play training runs of \vc~ without the gate, i.e., set $\beta_t=1$. For both versions of \vc, we record the episode rewards and the error in drift prediction. The latter is measured by taking the L2-norm of the difference between the true signature of the joint action projection ($\mathcal{E}$) and an agent's prediction via Eq.~\ref{eq:sde_prediction}. The result of this experiment in the Battle-Gather environment is shown in Fig.~\ref{fig:ablation_runs} (other environments show similar trends). 

We see that \vc~(no gate) converges to a slightly lower-valued policy than full \vc, but the true cost of suppressing the gate is visible in the drift prediction error (Fig.~\ref{fig:ablation_runs} right). While full \vc~ maintains a reasonably small error despite never observing other agents' actions or mean-fields, \vc~(no gate) shows a steadily increasing error until near the end of the training runs when the agents' exploration rate is annealed. 
If \vc~converges to a neighborhood of an MMNE, then a larger drift approximation error $\|\mathbf{u}_{\text{true}} - \mathbf{u}_{\psi_t}\|$ would expand the neighborhood around this MMNE, and this would be consistent with Fig.~\ref{fig:ablation_runs} (left). However, note that the condition in Eq.~\ref{eq:gate_condition} is likely violated in the "no gate" variant; therefore this experiment indicates that this condition may not be critical for convergence, at least in the environments studied. This experiment also suggests the gate acts as a crucial regularizer that constrains the effective drift, ensuring that the learned dynamics may remain stable and close to the true evolution, particularly in the presence of distributional shift or noise.

\paragraph{Experiment 3.} We do not claim that learned \vc~policies are dominant over those learned by the baselines; in fact, the theoretical analyses suggest that these policies may be of similar quality, and \vc~relies on estimation where baselines leverage accurate observation of mean-fields. Hence, to avoid evaluating $36$ pairings of \vc-opponent policies, we evaluate the \emph{best} \vc~policy (measured by mean self-play training performance during last 100 episodes) against various opponents. Our final experiment is designed to 
\begin{description}
    \item[Test 1: ] Evaluate the \emph{best} \vc~policy from self-play against OOD opponents;
    \item[Test 2: ] Evaluate the effect of relaxing the assumption that reward moments are observed in {\em every} step of test runs just as well as in training runs, i.e., $P(\mathbf{y}_t)<1.0$ in test runs.
    \item[Test 3: ] Pair-test the \emph{best} \vc~policy vs. the \emph{best} POMFQ policy (both from self-play training) against other opponents;
\end{description}
Note, \vc~is trained with $P(\mathbf{y}_t)=1.0$. We pair the best \vc~policy with all 6 policies of each opponent algorithm. For Test 2, we conduct test trials with three probabilities of observing $\mathbf{y}_t$ during test runs: $0, 0.5, 1.0$. The win rate of \vc~is recorded in each test pairing from 200 games. We report the mean and standard deviations of best \vc's win rates against each opponent, along with the p-values of one-sample t-test against $50\%$ (Test 1), in Table~\ref{tab:test_runs}. Cells that are significant at the 95\% level are highlighted in light green. For Test 2, we also conduct a paired test of significance between win rates with $P(\mathbf{y}_t)=0.0$ and $P(\mathbf{y}_t)=0.5$, and between win rates with $P(\mathbf{y}_t)=0.5$ and $P(\mathbf{y}_t)=1.0$. These p-values are shown in gray columns in Table~\ref{tab:test_runs}. Variations that are significant at the 95\% level are now highlighted in yellow.

We see that although variances are high in general, some settings are still statistically significant, indicating that the best \vc~policies can be competitive. 
In the \emph{Predator-Prey} environment, which features distinct agent types with heterogeneous action spaces and asymmetric interactions (unlike other environments), best \vc~achieves statistically significant dominance over baselines. 
However, removing observations entirely ($P(\mathbf{y}_t)$ in Table~\ref{tab:test_runs} changing from $0.5$ to $0$) degrades \vc's performance significantly, suggesting that the asymmetric dynamics does require periodic anchoring to correct filter drift. 
Best \vc~also defeats MFQ in \emph{Multi-Battle} significantly, but not POMFQ, potentially due to the latter's improved ability to accommodate dynamic neighborhoods compared to MFQ. These trends generally continue when $P(\mathbf{y}_t)$ is reduced to $0.5$ and then to $0.0$. When $P(\mathbf{y}_t)=0.0$, likelihood-based correction is completely turned off and \vc~is unable to resample even if the ESS is too low. This is expected to degrade even best \vc's win rate significantly, which does occur in Predator-Prey against MFQ and POMFQ, but surprisingly not in others. In particular, no significant difference is observed between $P(\mathbf{y}_t)=0.5$ and $P(\mathbf{y}_t)=1.0$ in any environment, which suggests that the filters retain a sufficient degree of predictivity and adaptability even with infrequent $\mathbf{y}_t$ correction.
The lack of significant advantage in \emph{Battle-Gather} indicates that best \vc~is just average, perhaps because this environment is more cooperative and homogeneous, where standard mean-field assumptions hold better.

The Test 3 results from the pair-test between best \vc~and best POMFQ (known to be the most competitive among the baselines) policies from self-play training, evaluated against same opponents, are shown in Table~\ref{tab:vcmeq_vs_pomfq}. Welch t-test shows no significant difference between these two policies, except in Predator-Prey against MFQ, although this advantage diminishes without $\mathbf{y}_t$ correction.

\section{Conclusion}
\vc~presents a principled departure from traditional mean-field RL by decoupling policy learning from direct observability and homogeneity assumptions. By grounding the estimation of population dynamics in value-based anchors and leveraging a latent action signature representation, \vc~demonstrates adaptability and some degree of practical robustness in heterogeneous many-agent systems without the knowledge of other agents' action spaces or mean-field distributions. The coincidence of MMNE with MFNE and DMFE in corresponding settings bridges the gap between this new formulation and classical theory, expanding the scope of applicable problems. We anticipate that \vc~will inspire further research into moment-based and latent-dynamic approaches for scalable, decentralized learning in heterogeneous many-agent environments.

\balance
\bibliographystyle{unsrtnat}
\bibliography{main}

\clearpage
\onecolumn
\appendix

\section*{APPENDIX: Value Anchored Reinforcement Learning in Many-Agent Systems}

\section{Theoretical Analysis}
\subsection{Proof of Lemma 1}
\label{sec:proof_lemma_1}
We note that
\[
    \|P_1-P_2\|_{TV}
    =\frac12\int_{\mathcal{X}}|P_1-P_2|\,d\bm{\alpha}.
\]
The Payne--Weinberger inequality gives
\begin{equation}
    \|v\|_2\leq c_{\mathcal{X}}\|\nabla v\|_2,
    \qquad v\in H^1(\mathcal{X}),\quad\int_{\mathcal{X}}v\,d\bm{\alpha}=0
    \label{eq:rev_poincare}
\end{equation}
on a convex domain~\citep{Payne60:Optimal}. 

\emph{Step 1: Drift estimates.}
The gate is nonnegative and independent of $\bm{\alpha}$. Cauchy--Schwarz and the spatial Lipschitz assumption therefore give
\begin{align*}
    &(\bm{\alpha}_1-\bm{\alpha}_2)^\top
        \bigl(\mathbf{u}(\bm{\alpha}_1,\boldsymbol{\zeta})
        -\mathbf{u}(\bm{\alpha}_2,\boldsymbol{\zeta})\bigr)\\
    &\quad=\beta(\boldsymbol{\zeta})(\bm{\alpha}_1-\bm{\alpha}_2)^\top
        \bigl(f_\psi(\bm{\alpha}_1,\boldsymbol{\zeta})-f_\psi(\bm{\alpha}_2,\boldsymbol{\zeta})\bigr)\\
    &\quad\leq\beta(\boldsymbol{\zeta})L_f^{\bm{\alpha}}
        \|\bm{\alpha}_1-\bm{\alpha}_2\|^2.
\end{align*}
Also $\|\mathbf{u}(\cdot,\boldsymbol{\zeta})\|_\infty\leq\beta_{\max}F$. The drift difference $\delta\mathbf{u}=\mathbf{u}(\cdot,\boldsymbol{\zeta}_1)-\mathbf{u}(\cdot,\boldsymbol{\zeta}_2)$ is decomposed as
\begin{equation*}
    \delta\mathbf{u}
    =\beta(\boldsymbol{\zeta}_1)
        \bigl(f_\psi(\cdot,\boldsymbol{\zeta}_1)-f_\psi(\cdot,\boldsymbol{\zeta}_2)\bigr)
    +\bigl(\beta(\boldsymbol{\zeta}_1)-\beta(\boldsymbol{\zeta}_2)\bigr)
        f_\psi(\cdot,\boldsymbol{\zeta}_2)
\end{equation*}
which yields
\begin{equation}
    \|\delta\mathbf{u}\|_\infty
    \leq\left(\beta_{\max}L_f^{\boldsymbol{\zeta}}+\frac{FL_\beta}{4}\right)
        \|\boldsymbol{\zeta}_1-\boldsymbol{\zeta}_2\|,
    \label{eq:rev_drift_sensitivity}
\end{equation}
since the logistic sigmoid satisfies $|\sigma'|\leq 1/4$.

\emph{Step 2: Weak formulation and coercivity.}
Define the bilinear form on $H^1(\mathcal{X})$ by
\begin{equation}
    \mathfrak{a}_{\boldsymbol{\zeta}}(v,w)
    =\int_{\mathcal{X}}\nabla w^\top\mathbf{D}\nabla v\,d\bm{\alpha}
     -\int_{\mathcal{X}}v\,\mathbf{u}(\bm{\alpha},\boldsymbol{\zeta})\cdot\nabla w\,d\bm{\alpha}.
    \label{eq:rev_form}
\end{equation}
The no-flux condition is incorporated into this formulation: a stationary density satisfies $\mathfrak{a}_{\boldsymbol{\zeta}}(P^*_{\boldsymbol{\zeta}},w)=0$ for every $w\in H^1(\mathcal{X})$. 

Let $V_0=\{v\in H^1(\mathcal{X}):\int_{\mathcal{X}}v\,d\bm{\alpha}=0\}$, equipped with the norm $\|\nabla v\|_2$. 
Equation~\eqref{eq:rev_poincare} makes this a Hilbert space. For $v\in V_0$,
\begin{align}
    \mathfrak{a}_{\boldsymbol{\zeta}}(v,v)
    &\geq\sigma_{\min}^2\|\nabla v\|_2^2
        -\beta_{\max}F\|v\|_2\|\nabla v\|_2\nonumber\\
    &\geq a_0\|\nabla v\|_2^2
    \geq\lambda_0\|v\|_2^2.
    \label{eq:rev_coercivity}
\end{align}
The form is bounded on $V_0\times V_0$, with bound $\|\mathbf{D}\|_{\mathrm{op}}+\beta_{\max}Fc_{\mathcal{X}}$ in the gradient norms. 

\emph{Step 3: Construction and normalization of the stationary density.}
By the Lax--Milgram theorem~\cite{Lax54:Parabolic}, there is a unique $h_{\boldsymbol{\zeta}}\in V_0$ satisfying
\begin{equation}
    \mathfrak{a}_{\boldsymbol{\zeta}}(h_{\boldsymbol{\zeta}},w)
    =\frac{1}{|\mathcal{X}|}\int_{\mathcal{X}}
        \mathbf{u}(\bm{\alpha},\boldsymbol{\zeta})\cdot\nabla w\,d\bm{\alpha},
    \qquad w\in V_0.
    \label{eq:rev_lax_milgram}
\end{equation}
Set $P^*_{\boldsymbol{\zeta}}=|\mathcal{X}|^{-1}+h_{\boldsymbol{\zeta}}$, where $h_{\boldsymbol{\zeta}}$ is the zero-mean correction to the uniform density. Since $\mathfrak{a}_{\boldsymbol{\zeta}}(|\mathcal{X}|^{-1},w)=-|\mathcal{X}|^{-1}\int_{\mathcal{X}}\mathbf{u}(\bm{\alpha},\boldsymbol{\zeta})\cdot\nabla w\,d\bm{\alpha}$, this $P^*_{\boldsymbol{\zeta}}$ solves the stationary weak equation. Subtracting the mean from an arbitrary test function shows that the equation holds on all of $H^1(\mathcal{X})$. Moreover, $\int_{\mathcal{X}}P^*_{\boldsymbol{\zeta}}\,d\bm{\alpha}=1$.

Positivity is supplied by the positive-kernel theorem for no-flux convection--diffusion operators: the stationary kernel is one-dimensional and generated by an almost-everywhere positive $H^1$ function~\citep[Theorem~1.1(i)]{Droniou08:Noncoercive}. Its hypotheses hold here because the interior of $\mathcal{X}$ is bounded, connected, and Lipschitz, $\mathbf{D}$ is bounded and uniformly elliptic, and the drift is bounded. The normalized weak solution just constructed is therefore positive almost everywhere.

Testing Eq.~\eqref{eq:rev_lax_milgram} with $h_{\boldsymbol{\zeta}}$ gives
\[
    a_0\|\nabla h_{\boldsymbol{\zeta}}\|_2^2
    \leq\frac{\beta_{\max}F}{\sqrt{|\mathcal{X}|}}
        \|\nabla h_{\boldsymbol{\zeta}}\|_2.
\]
If the gradient vanishes then $h_{\boldsymbol{\zeta}}=0$; otherwise division and Eq.~\eqref{eq:rev_poincare} yield
\[
    \|h_{\boldsymbol{\zeta}}\|_2
    \leq\frac{\beta_{\max}Fc_{\mathcal{X}}}{a_0\sqrt{|\mathcal{X}|}}.
\]
Since $h_{\boldsymbol{\zeta}}$ has zero mean, we obtain
\begin{align*}
    \|P^*_{\boldsymbol{\zeta}}\|_2^2
    &=\frac{1}{|\mathcal{X}|}+\|h_{\boldsymbol{\zeta}}\|_2^2\\
    &\leq\frac{1}{|\mathcal{X}|}
        \left[1+\left(\frac{\beta_{\max}Fc_{\mathcal{X}}}{a_0}\right)^2\right].
\end{align*}
Uniqueness among normalized stationary $H^1$ solutions also follows directly: their difference belongs to $V_0$ and has zero form energy, so Eq.~\eqref{eq:rev_coercivity} forces it to vanish.

\emph{Step 4: Evolution, invariance, and spectral separation.}
For general $v\in H^1(\mathcal{X})$, Young's inequality gives the shifted coercivity estimate
\[
    \mathfrak{a}_{\boldsymbol{\zeta}}(v,v)
    \geq\frac{\sigma_{\min}^2}{2}\|\nabla v\|_2^2
        -\frac{\beta_{\max}^2F^2}{2\sigma_{\min}^2}\|v\|_2^2.
\]
The bounded form therefore defines an analytic parabolic semigroup $e^{t\mathcal{L}_{\boldsymbol{\zeta}}}$ on $L^2(\mathcal{X})$; the form construction and positivity criteria are standard~\citep[Chapters~1, 2, and 4]{Ouhabaz05:Heat}. Its weak evolution equation is
\[
    \langle\partial_t P_t,w\rangle
    =-\mathfrak{a}_{\boldsymbol{\zeta}}(P_t,w).
\]
Taking $w=1$ proves mass conservation. Positivity can also be checked directly: testing with $-P_t^-$, where $P_t^-=\max\{-P_t,0\}$, and applying the preceding inequality gives
\[
    \frac12\frac{d}{dt}\|P_t^-\|_2^2
    \leq\frac{\beta_{\max}^2F^2}{2\sigma_{\min}^2}\|P_t^-\|_2^2.
\]
Gronwall's inequality shows that nonnegative initial data remain nonnegative. The stationary solution $P^*_{\boldsymbol{\zeta}}$ is fixed by this semigroup and hence defines an invariant probability measure.

Let $\delta P_t=e^{t\mathcal{L}_{\boldsymbol{\zeta}}}\delta P_0$ for any $\delta P_0\in L^2(\mathcal{X})$ with $\int_{\mathcal{X}}\delta P_0\,d\bm{\alpha}=0$. Mass conservation implies $\delta P_t\in V_0$ for almost every positive time. Testing with $\delta P_t$ gives
\begin{align*}
    \frac12\frac{d}{dt}\|\delta P_t\|_2^2
    &=-\mathfrak{a}_{\boldsymbol{\zeta}}(\delta P_t,\delta P_t)\\
    &\leq-\lambda_0\|\delta P_t\|_2^2.
\end{align*}
These identities hold first for regular solutions and then for weak solutions by the $H^1$--$(H^1)'$ energy identity and approximation of $L^2$ initial data. Integration yields $\|\delta P_t\|_2\leq e^{-\lambda_0t}\|\delta P_0\|_2$. Taking $\delta P_0=P_0-P^*_{\boldsymbol{\zeta}}$ proves Eq.~\eqref{eq:rev_decay}. Using $\|v\|_{L^1}\leq\sqrt{|\mathcal{X}|}\|v\|_2$, it also gives the explicit total-variation estimate
\[
    \|P_t-P^*_{\boldsymbol{\zeta}}\|_{TV}
    \leq\frac{\sqrt{|\mathcal{X}|}}{2}e^{-\lambda_0t}
        \|P_0-P^*_{\boldsymbol{\zeta}}\|_2.
\]
On the present smooth bounded domain, elliptic heat-kernel regularization maps finite initial measures to $L^2$ densities at every positive time; see the heat-kernel framework in \citet[Chapter~6]{Ouhabaz05:Heat}. Thus any invariant probability measure has an $L^2$ density. Applying the decay estimate to that invariant density and letting $t\to\infty$ proves uniqueness among all invariant probability measures.

For completeness, define $H_0=\{v\in L^2(\mathcal{X}):\int_{\mathcal{X}}v\,d\bm{\alpha}=0\}$. The semigroup estimate on $H_0$ implies that
\[
    (z-\mathcal{L}_{\boldsymbol{\zeta}}|_{H_0})^{-1}
    =\int_0^\infty e^{-zt}e^{t\mathcal{L}_{\boldsymbol{\zeta}}}|_{H_0}\,dt
\]
exists whenever $\operatorname{Re}z>-\lambda_0$. The decomposition
\[
    L^2(\mathcal{X})=\operatorname{span}\{P^*_{\boldsymbol{\zeta}}\}\oplus H_0
\]
is invariant under the semigroup, since $P^*_{\boldsymbol{\zeta}}$ is stationary and has integral one. Its restriction to the first summand is the identity, and the second summand has the resolvent just described. This proves the asserted simple zero eigenvalue and spectral separation.

\emph{Step 5: Stationary sensitivity.}
Let $\delta P=P^*_{\boldsymbol{\zeta}_1}-P^*_{\boldsymbol{\zeta}_2}\in V_0$ and $\delta\mathbf{u}=\mathbf{u}(\cdot,\boldsymbol{\zeta}_1)-\mathbf{u}(\cdot,\boldsymbol{\zeta}_2)$. Subtracting the two stationary weak equations, while keeping the form at $\boldsymbol{\zeta}_2$ on the left, gives
\begin{equation}
    \mathfrak{a}_{\boldsymbol{\zeta}_2}(\delta P,w)
    =\int_{\mathcal{X}}P^*_{\boldsymbol{\zeta}_1}
        \delta\mathbf{u}\cdot\nabla w\,d\bm{\alpha}.
    \label{eq:rev_difference}
\end{equation}
This subtraction also accounts for the change in the no-flux boundary condition.
Taking $w=\delta P$ yields
\[
    a_0\|\nabla\delta P\|_2^2
    \leq\|P^*_{\boldsymbol{\zeta}_1}\|_2
        \|\delta\mathbf{u}\|_\infty\|\nabla\delta P\|_2.
\]
Dividing when the gradient is nonzero, and using Eq.~\eqref{eq:rev_poincare}, gives
\begin{align*}
    \|P^*_{\boldsymbol{\zeta}_1}-P^*_{\boldsymbol{\zeta}_2}\|_{TV}
    &\leq\frac{\sqrt{|\mathcal{X}|}}{2}\|\delta P\|_2\\
    &\leq\frac{c_{\mathcal{X}}\sqrt{|\mathcal{X}|}}{2a_0}
        \|P^*_{\boldsymbol{\zeta}_1}\|_2\|\delta\mathbf{u}\|_\infty\\
    &\leq\frac{C_{\text{stab}}}{\sigma_{\min}^2}\|\delta\mathbf{u}\|_\infty,
\end{align*}
where the last step uses Eqs.~\eqref{eq:rev_density_bound} and~\eqref{eq:rev_stability_constant}; the volume factors cancel. Plugging Eq.~\eqref{eq:rev_drift_sensitivity} in, we get Eq.~\eqref{eq:rev_sensitivity}. 
\qed

\subsection{Proof of Theorem~\ref{thm:mmne_existence} }
\label{sec:proof_theorem_1}
We bound the Lipschitz constant of $\mathcal{T}$. Let $\boldsymbol{\zeta}_1, \boldsymbol{\zeta}_2 \in \mathcal{Z}$. The change in the fixed point 
is governed by the composition of the policy update and the density relaxation:
\begin{align}
    \|\mathcal{T}(\boldsymbol{\zeta}_1) - \mathcal{T}(\boldsymbol{\zeta}_2)\| 
    &= \| \mathbb{E}_{P^*_{\boldsymbol{\zeta}_1}}[\mathbf{m}] - \mathbb{E}_{P^*_{\boldsymbol{\zeta}_2}}[\mathbf{m}] \| \nonumber \\
    &\leq L_{\text{mom}} \| P^*_{\boldsymbol{\zeta}_1} - P^*_{\boldsymbol{\zeta}_2} \|_{TV}, \label{eq:moment_lip}
\end{align}

Using Eq.~\ref{eq:rev_sensitivity},
we get
\[
    \|\mathcal{T}(\boldsymbol{\zeta}_1) - \mathcal{T}(\boldsymbol{\zeta}_2)\| \leq \underbrace{\frac{C_{\text{stab}} L_{\text{mom}}}{\sigma^2_{\min}} \left(
\beta_{\max}L_f^{\boldsymbol{\zeta}} + \frac{FL_{\beta}}{4} \right)}_{\gamma_\beta} \|\boldsymbol{\zeta}_1 - \boldsymbol{\zeta}_2\|.
\]
Note that the constant $L_f^\zeta$ above is the {\em composite} Lipschitz constant from Assumption~\ref{ass:reg_dynamics}(2)(b), including the policy-response $L_{\mathbf{U}}^\pi\cdot L_\mathcal{B}$. Thus, this bound accounts for the change in the optimal policy $\mathcal{B}(\zeta)$ as $\zeta$ varies.

The contraction condition $\gamma_\beta < 1$ is satisfied if $\beta_{\max}$ is sufficiently small relative to the diffusion strength $\sigma_{\min}^2$ (which controls $\lambda$) and the coupling constants. This yields the condition in Eq.~\ref{eq:gate_condition}\footnote{Note that $C_{\text{stab}}$ also contains $\beta_{\max}$ (see Eq.\ref{eq:rev_stability_constant}), which yields a less clean bound on $\beta_{\max}$.}. By the Banach Fixed Point Theorem, $\mathcal{T}$ admits a unique fixed point $\boldsymbol{\zeta}^*$. In the rest of the proof, we unpack $\mathcal{T}(\boldsymbol{\zeta}^*)$ in steps:
\paragraph{Step 1: Verification of the Best Response Condition.}
Let $\{\pi^{i,*}\}_{i=1}^N \coloneqq \mathcal{B}(\boldsymbol{\zeta}^*)$. By construction of $\mathcal{B}$, 
\[
\pi^{i,*} \in \arg\max_{\pi} J^i(\pi, \boldsymbol{\zeta}^*), \quad \forall i \in \{1,\dots,N\}.
\]
This is precisely the Best Response requirement of the MMNE definition.

\paragraph{Step 2: Verification of the Moment Consistency Condition.}
Let $P^* \coloneqq \mathcal{S}(\boldsymbol{\zeta}^*)$ be the unique stationary density under the drift $\mathbf{u}(\cdot,\boldsymbol{\zeta}^*)= \mathbf{U}_{\text{true}}(\cdot,\mathcal{B}(\boldsymbol{\zeta}^*))$. 
By Lemma~\ref{lem:rev_stationarity}, $P^*$ is the unique invariant measure of the Fokker-Planck dynamics driven by the drift field generated by $\{\pi^{i,*}\}$. 
Substituting the fixed-point equation $\boldsymbol{\zeta}^* = \mathcal{T}(\boldsymbol{\zeta}^*)$ and the decomposition from Def.~\ref{def:operator_decomposition}:
\[
\boldsymbol{\zeta}^* = \mathcal{T}(\boldsymbol{\zeta}^*) = \mathcal{M}(\mathcal{S}(\boldsymbol{\zeta}^*)) = \mathcal{M}(P^*).
\]
This matches exactly the Moment Consistency requirement of the MMNE definition.
\qed

\subsection{Proof of Theorem~\ref{thm:meanfield_special_cases}}
\label{sec:app_meanfield_special_cases}

\paragraph{Return and best-response correspondence.}
Fix a native population field $m$, where $m=\bar{\mathbf{a}}$ in the MFG case and $m=\mu_a$ in the DMFG case, and let $\boldsymbol{\zeta}=\mathcal{H}(m)$. Assumption~\ref{ass:meanfield_reduction}(2) factors both the reward and transition kernels through this same summary. Consequently, when the native and represented problems use the same initial-state law, admissible deviation policies, and discounted objective, each deviation induces the same trajectory law and return in both descriptions:
\[
    J^i_{\mathrm{native}}(\pi,m)
    =J^i_{\mathrm{rep}}(\pi,\mathcal{H}(m)).
\]
Thus native best responses at $m$ are exactly represented best responses at $\mathcal{H}(m)$. This establishes the policy-optimality part of each claimed correspondence.

\paragraph{MFG population consistency.}
If $(\{\pi^{i,*}\},\bar{\mathbf{a}}^*)$ is an MFNE, the preceding return equality transfers its best-response inequalities to the represented problem at $\boldsymbol{\zeta}^*=\mathcal{H}(\bar{\mathbf{a}}^*)$. MFNE consistency says that the native mean action regenerated by this profile is $\bar{\mathbf{a}}^*$.
By Assumption~\ref{ass:meanfield_reduction}(3), for every best-response profile at a native field,
\[
    \mathcal{M}\!\left(\mathcal{S}(\boldsymbol{\zeta}^*)\right)
    =\mathcal{H}(\bar{\mathbf{a}}')
    =\mathcal{H}(\bar{\mathbf{a}}^*)
    =\boldsymbol{\zeta}^*.
\]
This is MMNE moment consistency, so the MFNE implies the corresponding MMNE.

Conversely, suppose $(\{\pi^{i,*}\},\boldsymbol{\zeta}^*)$ is an MMNE with $\boldsymbol{\zeta}^*=\mathcal{H}(\bar{\mathbf{a}}^*)$. Its best-response inequalities transfer to the native MFG by the same return equality. Its moment consistency gives
\[
    \mathcal{M}\!\left(\mathcal{S}(\boldsymbol{\zeta}^*)\right)=\boldsymbol{\zeta}^* =\mathcal{H}(\bar{\mathbf{a}}^*).
\]
Since the profile is a best response at the frozen native field, Assumption~\ref{ass:meanfield_reduction}(3) also gives
\[
    \mathcal{M}\!\left(\mathcal{S}(\boldsymbol{\zeta}^*)\right)
    =\mathcal{H}(\bar{\mathbf{a}}'),
\]
where $\bar{\mathbf{a}}'$ is its regenerated mean action. Injectivity of $\mathcal{H}$ therefore gives $\bar{\mathbf{a}}'=\bar{\mathbf{a}}^*$, the MFNE consistency condition.

\paragraph{DMFG population consistency.}
The population-level DMFE is a profile for which each $\pi^{i,*}$ is a best response to the common field $\mu_a$ and the regenerated field is $\mu_a'=\Psi(\{\pi^{i,*}\})=\mu_a$. Set $\boldsymbol{\zeta}^*=\mathcal{H}(\mu_a)$. Return equality transfers each agent's best-response condition to the represented problem at $\boldsymbol{\zeta}^*$. Exact calibration in Assumption~\ref{ass:meanfield_reduction}(3) with $\boldsymbol{\zeta}^*=\mathcal{H}(\mu_a)$ then yields
\[
    \mathcal{M}\!\left(\mathcal{S}(\boldsymbol{\zeta}^*)\right)
    =\mathcal{H}(\mu_a')=\mathcal{H}(\mu_a)=\boldsymbol{\zeta}^*,
\]
so the profile and encoded field form an MMNE.

Conversely, let $(\{\pi^{i,*}\},\boldsymbol{\zeta}^*)$ be an MMNE with $\boldsymbol{\zeta}^*=\mathcal{H}(\mu_a)$. Its best-response inequalities transfer to the native DMFG. Let $\mu_a'=\Psi(\{\pi^{i,*}\})$ be the native field regenerated by the joint profile. The MMNE moment condition and Assumption~\ref{ass:meanfield_reduction}(3) give
\[
    \mathcal{H}(\mu_a)
    =\boldsymbol{\zeta}^*
    =\mathcal{M}\!\left(\mathcal{S}(\boldsymbol{\zeta}^*)\right)
    =\mathcal{H}(\mu_a').
\]
Injectivity of $\mathcal{H}$ implies $\mu_a=\mu_a'$, establishing population consistency and hence the profile-level DMFE condition. Thus both equivalences hold on the respective images of $\mathcal{H}$.

\section{Implementation}
\label{sec:app_implementation}
Our code is cloned from \url{https://github.com/Sriram94/pomfrl} and edited for \vc; it is posted on GitHub at \url{https://github.com/madankc71/VAMEQ}. 

Coding assistants, specifically GitHub Copilot and OpenAI Codex, were used.

Most of the settings of \vc~are identical to MFQ/POMFQ. \vc~agents randomly generate their individual projection matrices, $\mathcal{E}^i$ (with standard normal coefficients), at the beginning and use it through training and tests. We use Tanh activation on DriftNet's outputs and L2 regularization on $\zeta$-embedding in the ValueNet architecture. 
For 6 trials with each algorithm, we use random seeds 1--6 with numpy.random. Hyperparameter values are shown in Table~\ref{tab:hyperparams}. Most of these values were selected by suggestion from coding assistants (the main criterion was to have a single set of values instead of environment specific variations), instead of via systematic parameter search. Parameter sensitivity analyses are left for a future extended evaluation.

\begin{table}[htbp] \centering                                                                                                                                                                                                     
\caption{Hyperparameter configurations for evaluated algorithms. IA2CDM parameters are same as MFAC (exists in the codebase but unused for this paper).}
\label{tab:hyperparams}
\begin{tabular}{lcccc} 
\toprule                                                                                                           
\textbf{Hyperparameter} & \textbf{\vc} & \textbf{POMFQ} & \textbf{MFQ} & \textbf{IA2CDM} \\ \midrule                                                                                                                                                                                                       
   \textit{Common Optimization} & & & & \\
    Learning Rate ($\alpha$) & $1 \times 10^{-4}$ & $1 \times 10^{-4}$ & $1 \times 10^{-4}$ & $1 \times 10^{-4}$ \\
     Discount Factor ($\gamma$) & $0.95$ & $0.95$ & $0.95$ & $0.95$ \\
     Batch Size & $64$ & $64$ & $64$ & 12,500 \\
     Update Frequency & every episode & every episode & every episode & every episode \\
     Experience Buffer Size & $80,000$ & $80,000$ & $80,000$ & 12,500 \\
     \midrule                                                                                                                                                                                                       
     \textit{Architecture} & & & & \\
     Hidden Layer Units & $\{32, 64, 128\}$ & $\{32, 32, 128, 64, 32\}$ & $\{32, 32, 128, 64, 32\}$ & $\{256, 512\}$ \\
     Activation Function & ReLU / Tanh & ReLU & ReLU & ReLU \\
     $\zeta$-regularization (L2) coeff. & $10^{-3}$ & - & - & - \\
     \midrule                                                                                                                                                                                                       
     \textit{\vc~specific} & & - & - & - \\
     Particle Count ($K$) & $150$ & - & - & - \\
     Diffusion Coefficient ($\sigma^2$) & $0.07$ & - & - & - \\
     Reseed noise ($\sigma_{\text{seed}}$) & $0.01$ & - & - & - \\
     Resampling Threshold ($\eta$) & $0.65$ & - & - & - \\
     Reseed Fraction ($\rho$) & $0.2$ & - & - & - \\
     Signature Dimension ($d_V$) & $16$ & - & - & - \\
     $\lambda_{\text{conf}}$ & 0.01 & - & - & - \\
     
\bottomrule                                                                                                                                                                                                    
     \end{tabular}                                                                                                                                                                                                  
\end{table}  

We also show the domain sizes in Table~\ref{tab:domain_sizes}.

\begin{table}
\begin{center}
\caption{Size of experimental domains. Each domain features 2 teams with asymmetry in Predator-Prey. The sizes are shown for agents in team1 + team2}
\label{tab:domain_sizes}
\begin{tabular}{|l|r|r|r|}
  \hline
  Environment & \#Agents & \#Actions & \#State-features (Env)\\
  \hline
 \hline
Multi-Battle &  $25+25$ & $21+21$ & $34+34$ \\
\hline
Battle-Gather & $25+25$  & $21+21$ & $34+34$ \\
\hline
Predator-Prey & $20+40$ & $13+9$ & $14+10$ \\ 
 \hline
\end{tabular}
\end{center}
\end{table}

\section{Training Runtimes}
All experiments were conducted on 2x Intel Xeon 6248R CPUs (3.00GHz each) running Ubuntu 24.04, with up to 4 threads allowed for each training/test run and utilizing no more than 0.5 GB RAM for any run. Table~\ref{tab:runtimes} shows the approximate runtimes of various algorithms in hours for each training run.
\begin{table}
\begin{center}
\caption{Approximate training time in hours.}
\label{tab:runtimes}
\begin{tabular}{|l|r|r|r|r|}
  \hline
  Environment & MFQ & POMFQ & IA2CDM & \vc \\
  \hline
 \hline
Multi-Battle &  $\approx 8.5$ & $\approx 10$ & $\approx 12$ & $\approx 12$\\
\hline
Battle-Gather & $\approx 7.5$  & $\approx 9$ & $\approx 11$ & $\approx 11$\\
\hline
Predator-Prey & $\approx 10.5$ & $\approx 12$ & $\approx 14.5$  & $\approx 12.5$\\ 
 \hline
\end{tabular}
\end{center}
\end{table}

\section{Limitations and Future Directions}
\label{sec:app_limitations}
Despite its advantages, \vc~has several limitations. First, the computational overhead of maintaining and updating a particle filter, along with training the drift, gate, and observation networks, is higher than that of standard MFQ. Future work could 
explore efficient approximations, such as variational inference or reduced-order models, to scale \vc~to larger populations and higher-dimensional action spaces. Second, \vc~currently requires access to aggregate reward moments. While Experiment 3 shows some 
robustness to missing observations during the execution phase, training from scratch likely requires these signals. Developing self-supervised mechanisms to bootstrap the observation model or leveraging local reward statistics in a fully decentralized manner remains an open challenge. Third, the relation between MMNE and MFNE/DMFE relies on exact calibration: for every best-response profile, the stationary first two signature moments generated by \vc's dynamics must equal the moment encoding of the population field regenerated by the native game. This condition 
may be difficult to verify when population updates or best responses are not directly observable. If calibration fails, the MMNE existence result still applies under its regularity assumptions, but the correspondence to a native MFNE or DMFE need not hold; moreover, we currently provide no bound on the resulting equilibrium mismatch. Future work could quantify calibration error in controlled experiments, develop learning procedures that align signature dynamics with policy-induced population updates, and establish approximate-equivalence bounds under suitable regularity conditions to determine when an approximately calibrated MMNE remains close to a native equilibrium.
Finally, our evaluation is limited to discrete action spaces within MAgent; generalizing \vc~to continuous, high-dimensional action spaces would
require careful design of the signature projection $\mathcal{E}$ and the particle dynamics.

\end{document}